\documentclass[11pt,a4paper]{article}
\usepackage[T1]{fontenc}
\usepackage[utf8]{inputenc}
\usepackage{lmodern}
\usepackage[margin=27mm]{geometry}
\usepackage{microtype}
\usepackage{amsmath,amssymb,amsthm,mathtools}
\usepackage{booktabs,array,tabularx,longtable}
\usepackage{enumitem}
\usepackage{xcolor}
\usepackage[numbers,sort&compress]{natbib}
\usepackage{xurl}
\usepackage{hyperref}
\providecommand{\doi}[1]{doi: \href{https://doi.org/#1}{\nolinkurl{#1}}}
\hypersetup{colorlinks=true,linkcolor=blue!45!black,
  citecolor=green!35!black,urlcolor=blue!50!black,
  pdftitle={Unsafe Higher-Order Recursion Schemes Can Generate Non-Context-Sensitive Word Languages},
  pdfauthor={Yuya Uezato}}
\setlist{topsep=4pt,itemsep=3pt,parsep=0pt}
\numberwithin{equation}{section}
\newtheorem{theorem}{Theorem}[section]
\newtheorem{lemma}[theorem]{Lemma}
\newtheorem{proposition}[theorem]{Proposition}
\newtheorem{corollary}[theorem]{Corollary}
\theoremstyle{definition}
\newtheorem{definition}[theorem]{Definition}
\newtheorem{example}[theorem]{Example}
\theoremstyle{remark}

\DeclareMathOperator{\ord}{ord}
\DeclareMathOperator{\supp}{supp}
\DeclareMathOperator{\rev}{rev}
\DeclareMathOperator{\pre}{pre}

\DeclareMathOperator{\Out}{Out}
\DeclareMathOperator{\names}{names}
\DeclareMathOperator{\cnt}{cnt}
\DeclareMathOperator{\hist}{hist}
\DeclareMathOperator{\comb}{comb}
\newcommand{\Part}{\mathsf{Part}}
\newcommand{\N}{\mathbb N}
\newcommand{\eps}{\varepsilon}
\newcommand{\W}{\mathcal W}
\newcommand{\T}{\mathcal T}
\DeclareRobustCommand{\Complexity}[1]{%
  \ensuremath{\mathord{\text{\normalfont\bfseries #1}}}}
\newcommand{\EXP}[1]{\ensuremath{\Complexity{EXP}_{#1}}}
\newcommand{\EXPTIME}{\Complexity{EXPTIME}}
\newcommand{\TwoEXPTIME}{\Complexity{2-EXPTIME}}
\newcommand{\NEXPTIME}{\Complexity{NEXPTIME}}
\newcommand{\PSPACE}{\Complexity{PSPACE}}
\newcommand{\NP}{\Complexity{NP}}
\newcommand{\CSL}{\Complexity{CSL}}
\newcommand{\DTIME}{\Complexity{DTIME}}
\newcommand{\DSPACE}{\Complexity{DSPACE}}
\newcommand{\NSPACE}{\Complexity{NSPACE}}
\newcommand{\Cont}[1]{\Theta_{#1}}
\newcommand{\Pool}{\mathsf{Pool}}
\newcommand{\States}{\mathcal Q}
\newcommand{\Xmark}{\mathsf X}
\newcommand{\Dmark}{\mathsf D}
\newcommand{\Zmark}{\mathsf Z}
\newcommand{\push}[1]{\mathsf{push}_{#1}}
\newcommand{\pop}[1]{\mathsf{pop}_{#1}}
\newcommand{\Move}{\mathsf{move}}
\newcommand{\Zero}{\mathsf{zero}}
\newcommand{\Read}{\mathsf{Read}}
\newcommand{\END}{\mathsf{end}}
\newcommand{\ONE}{\mathrm{One}}
\newcommand{\NEXT}{\mathrm{Next}}
\newcommand{\EMPTY}{\mathrm{Empty}}
\newcommand{\ADD}{\mathrm{Add}}
\newcommand{\br}{\mathsf{br}}
\newcommand{\defend}{\hfill$\triangleleft$}

\title{Unsafe Higher-Order Recursion Schemes\\
Can Generate Non-Context-Sensitive Word Languages}
\author{Yuya Uezato\\
CyberAgent, Inc.\\
National Institute of Informatics (NII)\\
\texttt{uezato\_yuya@cyberagent.co.jp}}
\date{}

\begin{document}

\maketitle

\begin{abstract}
We construct a fixed unsafe word recursion scheme of order at most seven
whose language is \textbf{2-EXPTIME}-complete and hence not context-sensitive.
More generally, for every integer $m\geq1$, we construct a fixed scheme of order at most $m+5$ whose word language is $m$-\textbf{EXPTIME}-complete.
Safe word languages at every order and unsafe word languages up to order three were already known to be context-sensitive.
Our result gives a negative answer to the open question of whether all
unsafe higher-order word languages are context-sensitive.
\end{abstract}

\section{Introduction}\label{sec:intro}

A higher-order recursion scheme is a finite system of typed rewrite
rules. Allowing nonterminals to take functions as arguments gives a rich
hierarchy of word and tree languages. We study \emph{fixed-language
membership}: the scheme is fixed once and for all, and the input to the
decision problem is only the proposed finite output.
This distinction matters. A high membership complexity when the scheme
is part of the input does not by itself imply a high membership
complexity for any one fixed scheme.

Write $\W_j$ for the word languages generated by nondeterministic
outside-in (OI) word schemes of order at most $j$, with no safety
restriction. Write $\T_j$ for the languages of preorder encodings of
finite ranked trees generated by nondeterministic OI tree schemes of
order at most $j$, also without a safety restriction.
The orders of all nonterminals count toward the order of a scheme.
Calling a language an order-$j$ word language means that it belongs to
$\W_j$; this does not assert that $j$ is its least possible generating
order.
Let $\EXP{m}$, also written $m$-$\EXPTIME$, denote deterministic
$m$-fold exponential time, with
$\EXP{1}=\EXPTIME$ and $\EXP{2}=\TwoEXPTIME$.
Write $\CSL$ for the class of context-sensitive languages.
Section~\ref{sec:prelim} gives the precise definitions.

\begin{theorem}[Fixed complete languages]\label{thm:main}
For every integer $m\geq1$, there are fixed languages
\[
  L_m\in\W_{m+5}
  \qquad\text{and}\qquad
  K_m\in\T_{m+4}
\]
that are $\EXP{m}$-complete under deterministic logspace
many-one reductions.
\end{theorem}

\paragraph{What changes compared with the known positive results.}
\emph{Unsafe higher-order word languages need not be context-sensitive.}
A fixed order-seven language already lies outside $\EXPTIME$, and hence
outside the context-sensitive languages.
Every fixed \emph{safe} word language belongs to $\NP$ and has a
deterministic linear-space membership algorithm, regardless of its order
\citep{InabaManeth2008,EngelfrietInabaManeth2021}.
For unsafe grammars, safety is immaterial at word order two
\citep{AehligDeMirandaOng2005,AsadaKobayashi2016}, and Kobayashi, Inaba, and Tsukada proved
context-sensitiveness for order-two tree languages and hence for
order-three word languages
\citep{KobayashiInabaTsukada2014,AsadaKobayashi2016}.
These results support a natural positive extrapolation: perhaps removing
safety still leaves every fixed word language context-sensitive.
Theorem~\ref{thm:main} rules out that extrapolation.
The difference appears within one fixed language; it does not come from
allowing the scheme to vary with the input.
All grammar languages in this comparison use nondeterministic OI
finite-output semantics, and each membership bound is for a fixed
language. In the table, $n$ denotes output length.

\begin{center}
\small
\begin{tabularx}{\linewidth}{@{}p{.32\linewidth}X@{}}
\toprule
Language or family & Membership complexity\\
\midrule
Safe word languages, all orders &
Every language is in $\NP\cap\DSPACE(O(n))$.\\
Unsafe word languages, order at most $3$ &
Every language is context-sensitive.\\
The fixed witness $L_1\in\W_6$ &
$\EXPTIME$-complete.\\
The fixed witness $L_2\in\W_7$ &
$\TwoEXPTIME$-complete; outside $\EXPTIME$ and $\CSL$.\\
\bottomrule
\end{tabularx}
\end{center}

\begin{corollary}[Failure of context-sensitiveness]\label{cor:noncsl}
There is a fixed word scheme of order at most seven whose language is not
in $\EXPTIME$, not in $\PSPACE$, and not context-sensitive.
The same statements hold for the preorder language of a fixed
tree scheme of order at most six.
The word witness is not generated by any safe higher-order word scheme,
regardless of its order.
\end{corollary}
\begin{proof}
The deterministic time hierarchy gives
$\EXPTIME\subsetneq\EXP{2}$.
If either complete witness at $m=2$ belonged to $\EXPTIME$, closure
under logspace many-one reductions would give the reverse inclusion.
Now use
$\CSL\subseteq\PSPACE\subseteq\EXPTIME$.
Every safe higher-order word language is context-sensitive, so the same
word witness lies outside their union over all orders.
\end{proof}

The context-sensitiveness of unsafe higher-order languages was already
discussed as an open problem by Kobayashi, Inaba, and Tsukada in their
FoSSaCS 2014 paper \citep[Section~1]{KobayashiInabaTsukada2014}.
Ong subsequently highlighted the question for word languages in his
LICS 2015 survey \citep[Section~VI(c)]{Ong2015}.
Engelfriet, Inaba, and Maneth also asked whether their complexity
bounds for safe high-level languages extend to unsafe ones
\citep[Section~14]{EngelfrietInabaManeth2021}.
Corollary~\ref{cor:noncsl} answers the context-sensitiveness question
negatively and rules out this extension of the safe-language bounds.

The word language $L_2$ also establishes the separation proposed by the
\emph{nondeterministic safety conjecture}
\citep[Section~VI(b)]{Ong2015} at order at most seven, and hence at every
larger order: one unsafe word language is not generated by any safe
higher-order word scheme, regardless of the latter's order.
This does not settle the conjecture at word orders three through six.
Thus the result concerns both space complexity and expressive power.

The word witness $L_2$ is also hard for nondeterministic exponential
time, denoted $\NEXPTIME$, under logspace many-one reductions.
Indeed, enumerating the computation paths of a nondeterministic machine
running in time $2^{n^{O(1)}}$ takes deterministic time
$2^{2^{n^{O(1)}}}$, so $\NEXPTIME\subseteq\EXP{2}$.

\paragraph{Scope.}
The upper bounds in Theorem~\ref{thm:main} concern the two constructed
languages, including all their outputs. They are not upper bounds for
every language in $\W_{m+5}$ or $\T_{m+4}$.
We do not claim that seven is the smallest word order admitting a
non-context-sensitive language.
If the order-six witness belonged to $\PSPACE$, its
$\EXPTIME$-completeness would imply $\PSPACE=\EXPTIME$.
Thus order-six completeness alone does not establish an unconditional
separation from the context-sensitive languages. The order-seven
witness gives the unconditional separation above.

\subsection{Proof ideas}\label{sec:overview}

\paragraph{A large stack with a small input interface.}
Fix $k\geq2$. A classical characterization and a same-order storage
normalization give a \emph{fixed} two-way nondeterministic automaton
$A$ with an ordinary copying stack of order $k$ and an
$\EXP{k-1}$-complete language
\citep{Engelfriet1991,Engelfriet2019}.
We call this work stack the \emph{native stack}; it already supplies
the difficult computation.
The remaining task is to internalize the read-only input tape.
For an input of length $n$, the head position ranges from $0$ to
$n+1$. We represent it using $N=n+1$ names, regardless of the
length of the source computation.

\paragraph{A final audit makes every earlier counter step exact.}
Create $N=n+1$ different names and distribute them among three current
pool registers $P_H,P_T,P_R$. A pool is a finite list of name
occurrences; selecting an occurrence does not remove it. The three
pool sizes represent a head position, a temporary counter, and a
reserve, respectively.
A \emph{generation} is the triple of current pool values; it contains
exactly $N$ occurrences in total. A \emph{regeneration} constructs the
next triple in three additional scratch registers, using exactly $N$
selections from the old current pools, and then installs the scratch
values as the new current values. Thus the program uses six pool
registers in total.

Choices may locally repeat or omit names. No new names are introduced
after initialization, and a name lost when a regeneration commits can
never return. The final output segment, called the \emph{audit}, lists
codes of names selected from the current pools. An audit is \emph{full}
if it contains every initialized name at least once; otherwise it is
\emph{partial}. Any execution producing a requested full audit must
therefore have retained every name in every generation. Since each
generation has exactly $N$ occurrences, each name occurs exactly once.

For instance, start with the three pools $[1,2]$, $[\,]$, and $[3]$.
Rebuilding them as $[1]$, $[1]$, and $[3]$ still produces three
occurrences, but loses name $2$. No later rebuilding can recover that
name. Requiring the final audit to contain $1,2,3$ therefore excludes
this choice, however long the intervening computation is. This is how
a condition on the final output constrains every earlier regeneration.

For example, to move one unit from $H$ to $T$, send the first selected
name from the old $H$ pool to the new $T$ pool, and preserve the pool
label on every other selection. Under a full audit this decreases
the head counter by one and increases the temporary counter by one. To test that the
$H$ counter is zero, rebuild the generation without selecting from
$P_H$. Any name actually in that pool would then be lost. Equality
with the requested output therefore forces a sequence of exact counter
operations. The machine itself never rereads or checks its output.

\paragraph{Input reads use temporary word copies.}
Replace the bottom of each native word by a common prefix holding
the input and $N$ copies of a marker $\Xmark$.
A separator at the end of this prefix acts as the source's logical
bottom. Guarded source operations preserve the prefix: adding it
commutes with every source stack transition.
Temporary private copies let the input interface inspect it.
To read the input, duplicate the current word using
$\push{2}$, strip its work part, and use the head counter to scan to
the requested position. A matching $\pop{2}$ restores the saved native
word.
The counter operations invoked during the scan have their own nested
temporary copies. Each regeneration counts its $N$ selections by
popping exactly the $N$ markers $\Xmark$ on a private copy.
Only order-two copying is needed for this interface, at every source
order $k\geq2$. The calls have nesting depth at most two, so their
return locations and the finite information carried by the reader fit
in finite control.

\paragraph{A stack restoration must use the current pools.}
Input positions are global to a two-way pushdown automaton: popping its
work stack does not rewind its input head.
Likewise, our continuation representation of a saved native stack never
captures a pool value. Invoking it supplies the current pools.
This preserves the correct input position and ensures that restoring an
older native stack cannot recover a previously lost name.
There is a single sequence of generations along a simulated accepting
path. No universal branching or counter snapshot is needed.

\paragraph{Selecting a name must commit before copying it.}
Outside-in rewriting does not evaluate an argument before substituting
it. A suspended nondeterministic choice can make different choices after
it is duplicated.
We therefore represent a pool as a selector that receives a
continuation. It first chooses a deterministic code term for one name
and then invokes the continuation on that term.
The chosen term can safely be placed in a new pool or used more than
once. Section~\ref{sec:codes} proves this property at the level of rewrite
rules.

\paragraph{Name symmetry yields an upper bound for all outputs.}
The audit in an arbitrary requested output may mention only some names,
so a membership algorithm must also handle executions that lose names.
During the silent simulation, names are selected from pools and copied.
The machine cannot inspect their numerical values, compare names, or
inspect the order or multiplicity of occurrences in a pool.
We therefore record how many names have each of the $2^6=64$
pool-membership patterns.

Initially all names lie in the same pool. Permuting their identities
throughout a silent computation preserves its control and native-stack
path. First check that every requested name belongs to the initialized
set, and let $d$ be the number of distinct names requested by the audit.
By name symmetry, that audit is possible if and only if some execution
reaches the audit phase with at least $d$ distinct names available in
the current pools.
The order and repetitions of the requested names impose no further
condition, because audit selection does not remove them.
This symmetry gives an exact polynomial-size reachability construction
on an ordinary order-$k$ stack, and hence an $\EXP{k-1}$ upper bound.

\paragraph{Organization.}
Section~\ref{sec:related} discusses the earlier language results.
Section~\ref{sec:prelim} develops the typed calculus and stack model with
examples; Section~\ref{sec:source} supplies the fixed source automata.
Sections~\ref{sec:conservation}--\ref{sec:protocol} construct the audited
simulation. Section~\ref{sec:compilation} gives the typed compilation,
and Section~\ref{sec:upper} proves the upper bounds.
Appendix~\ref{app:normalization} proves the storage-model
normalization used in the source construction.

\section{Related work}\label{sec:related}

Safety, nondeterminism, and evaluation strategy are separate choices.
The results on word and finite tree languages compared directly with
Theorem~\ref{thm:main} use nondeterministic OI semantics. Below, we
distinguish these from inside-out (IO) languages and from the single,
possibly infinite tree produced by a deterministic scheme.

\paragraph{Safe nondeterministic OI word languages.}
The classical OI hierarchy, also called the Maslov hierarchy, admits
equivalent descriptions by safe nondeterministic higher-order word
grammars and one-way nondeterministic iterated pushdown automata
\citep{Damm1982,DammGoerdt1986,Ong2015}.
Inaba and Maneth studied output languages obtained by applying a fixed
finite composition of nondeterministic OI macro tree transducers to a
regular tree input language. For each such fixed output language, they
proved membership in $\NP$ and in nondeterministic linear space
\citep[Theorem~8]{InabaManeth2008}. Their Corollary~9 applies these bounds
to the safe OI word hierarchy.
Deterministic linear-space membership follows from
\citet[Theorem~67 and Corollary~68]{EngelfrietInabaManeth2021}, who
also credit Inaba's earlier doctoral thesis.
Thus every fixed safe OI word language belongs to
$\NP\cap\DSPACE(O(n))$, where $n$ is the candidate word length.
Our word witness at order at most seven lies outside $\EXPTIME$, so no
increase of order within the safe hierarchy can generate it.

\paragraph{Unsafe nondeterministic OI languages at low orders.}
Aehlig, de Miranda, and Ong proved that every word language generated
by a homogeneously typed order-two OI grammar has a safe
nondeterministic order-two presentation
\citep[Theorem~1 and Corollary~1]{AehligDeMirandaOng2005}.
Homogeneous types are recalled in Section~\ref{sec:prelim}.
Asada and Kobayashi give a proof in the unrestricted simple-type
setting used here \citep[Section~5.1]{AsadaKobayashi2016}.
Kobayashi, Inaba, and Tsukada established nondeterministic linear-space
membership for each fixed unsafe order-two OI tree grammar
\citep[Corollary~1, corrected full version]{KobayashiInabaTsukada2014}.
Together with the word/frontier correspondence below, this gives
context-sensitiveness of unsafe nondeterministic OI word languages
of order at most three
\citep[Section~5.3]{AsadaKobayashi2016}.

\paragraph{Words and finite trees.}
The frontier of a finite ranked tree is the word obtained by reading
its leaf labels from left to right.
For nondeterministic OI grammars without a safety restriction,
Asada and Kobayashi identify
order-$(j+1)$ word languages with frontier languages of order-$j$
tree grammars, for every $j\geq0$
\citep[Theorems~4 and~5]{AsadaKobayashi2016}.
Their correspondence eliminates dummy leaves and interprets a
distinguished singleton leaf as the empty word; the remaining
frontiers contain no occurrences of that distinguished symbol.
Our tree construction lowers the order of the name-code type by one.
Its membership problem specifies the entire finite tree through its
preorder encoding, whereas a frontier specifies only the leaves.

\paragraph{Deterministic generation and recognition.}
In the standard setting of deterministic recursion schemes, each
nonterminal has at most one rule, and the scheme denotes the single,
possibly infinite value tree obtained by unfolding its rules.
These value trees have a same-order characterization by collapsible
pushdown tree generators \citep{HagueMurawskiOngSerre2017}.
Parys proved that a deterministic order-two scheme has a value tree
that no deterministic safe scheme of any order generates
\citep{Parys2012,Parys2020}.
His underlying word-language theorem separates deterministic order-two
collapsible pushdown recognizers from deterministic non-collapsible
recognizers of every order.
Allowing the non-collapsible recognizer to be nondeterministic changes
the comparison: for word recognition at order two, collapse can be
eliminated when the resulting recognizer is allowed to be nondeterministic
\citep{AehligDeMirandaOng2005}.
Ong accordingly distinguishes the value-tree safety conjecture from
its nondeterministic word-language version
\citep[Sections~III.D and~VI(b)]{Ong2015}.
Our result establishes the latter separation at word order at most
seven.

Under our complete finite-output semantics, a scheme with at most one
rule per nonterminal has at most one finite output. To see this, compare
two output derivations and induct on the first: at a nonterminal, both
must use the same head step; at a terminal, apply the induction
hypothesis to each corresponding pair of children.
A deterministic word scheme therefore generates either the empty
language or a singleton.
Languages recognized by deterministic automata reading an input word,
and languages extracted from branches of a single value tree, can
contain many words; they use different notions of input or output.

\paragraph{Inside-out word and term languages.}
The OI/IO distinction concerns when an argument's choices are resolved.
At ground type, IO evaluation resolves the argument before substitution,
so duplicating its value repeats the same choice. OI evaluation may
instead duplicate a pending choice; Section~\ref{sec:prelim} illustrates
this difference.
For the classical hierarchy of safe nondeterministic IO word languages,
Engelfriet, Inaba, and Maneth also prove deterministic linear-space
membership at every fixed level
\citep[Corollary~52]{EngelfrietInabaManeth2021}.
For unsafe nondeterministic grammars, Kobele and Salvati establish
decidability of emptiness and membership under both IO and OI
semantics in the more general setting of languages of simply typed
$\lambda$-terms \citep{KobeleSalvati2015}.
Their IO-to-OI translation raises the order by two and need not
preserve safety. These decidability and translation results do not
give an IO counterpart of the fixed-order membership bounds proved
here for OI word languages.

\paragraph{IO and OI for deterministic value trees.}
Haddad studies evaluation strategies for deterministic schemes that
generate a single value tree \citep[Theorems~2 and~6]{Haddad2012}.
An OI value tree generated at order $r$ has an IO presentation at
order $r+1$, while an IO value tree generated at order $r$ has
an OI presentation at the same order.
The IO conventions also matter: Haddad allows an argument with no
rewrite redex, including a partially applied nonterminal, whereas
Kobele and Salvati require IO values to contain no nonterminals
\citep[Section~3.1]{KobeleSalvati2015}.
These statements concern the specified value-tree or term-language
semantics; they do not establish equivalence of nondeterministic IO
and OI word languages at a fixed order.

\paragraph{Iterated pushdown complexity.}
Engelfriet's language characterizations identify the deterministic
iterated-exponential classes recognized by two-way nondeterministic
iterated pushdown automata \citep{Engelfriet1991}.
His corrigendum repairs the underlying alternation convention while
preserving the other results used here \citep{Engelfriet2019}.
We use a one-head nondeterministic language characterization for the
source and an ordinary nondeterministic reachability bound for the
upper bound. The latter is $(k-1)$-fold exponential for native order
$k$, as also stated by Hague and Ong
\citep[Section~3.5]{HagueOng2008}.
The source automaton is fixed; the reachability system used to decide a
requested output is the polynomial-size quotient constructed from that
output. These two uses of automata have different roles.

\section{Preliminaries: types, finite outputs, and stacks}
\label{sec:prelim}

We give all syntactic and operational definitions used in the
construction. The external complexity theorems used in the proof are
stated in Section~\ref{sec:source}.

\subsection{Words, trees, and complexity classes}

For a finite alphabet $\Sigma$, $\Sigma^*$ denotes the set of finite
words over $\Sigma$, $\eps$ the empty word, and $|w|$ the length of $w$.
The word $\rev(w)$ is obtained by reversing $w$.
Write $\N:=\{0,1,2,\ldots\}$.
For $N\geq1$, write $[N]:=\{1,\ldots,N\}$.
For lists, use square brackets: $[x_1,\ldots,x_\ell]$ is the list of
the displayed elements, and $[\,]$ is the empty list. Write $x::A$
for a list with first element $x$ and remaining list $A$.

\begin{definition}[Ranked trees and preorder]\label{def:trees}
A ranked alphabet is a finite set of symbols with a fixed nonnegative
integer arity for each symbol. Its finite trees are generated by
\[
  t::=a(t_1,\ldots,t_d)
  \quad\text{when }a\text{ has arity }d.
\]
Their preorder encoding is
\[
  \pre\bigl(a(t_1,\ldots,t_d)\bigr)
  :=a\,\pre(t_1)\cdots\pre(t_d).
\]
Each ranked symbol is one letter of the encoding alphabet.
\defend
\end{definition}

\paragraph*{Example.}
If $a$ is unary, $b,e$ are nullary, and $\br$ is binary, then
$\br(a(b),e)$ has preorder $\br\,a\,b\,e$.
Arity determines the end of each subtree, so parentheses are unnecessary.
To parse this word, $\br$ first asks for two subtrees; $a\,b$
completes the first one, and $e$ completes the second. The shorter
word $\br\,a\,b$ is incomplete because the second subtree is missing.
In particular, a word is a tree encoding only if it parses into
exactly one complete tree. Its length is the number of tree nodes.

In resource bounds, $n$ denotes the input length. We write
$\DTIME(f(n))$, $\DSPACE(f(n))$, and $\NSPACE(f(n))$
for the classes decidable in deterministic time, deterministic space,
and nondeterministic space $O(f(n))$, respectively.
The classes $\NP$ and $\PSPACE$ consist of languages decidable in
nondeterministic polynomial time and deterministic polynomial space,
respectively.
For a nonnegative real argument $t$, define the iterated exponential
functions by
\[
  \exp_0(t):=t,\qquad
  \exp_{j+1}(t):=2^{\exp_j(t)}\quad(j\geq0).
\]
Thus $\exp_1(3)=8$ and $\exp_2(3)=256$: increasing the subscript
adds a level to the exponential tower. For $j\geq1$, let
\[
  \EXP{j}:=\bigcup_{c\in\N,\ c\geq1}\DTIME(\exp_j(n^c)).
\]
Constant factors and the treatment of finitely many short inputs do not
affect these classes.
A deterministic logspace many-one reduction from a language $L$ to a
language $K$ is a total function $f$ computable using
$O(\log(|x|+2))$ work space, with a read-only input tape and a
write-only output tape. It must satisfy $x\in L$ if and only if
$f(x)\in K$.
All reductions below have polynomial output length.
We allow the empty word in context-sensitive languages. With this
convention, $\CSL=\NSPACE(n)$.

\subsection{The simply typed applicative calculus}

\begin{definition}[Types and terms]\label{def:types}
Simple types are generated by
\[
 \tau::=o\mid \sigma\to\tau,
 \qquad
 \ord(o):=0,\qquad
 \ord(\sigma\to\tau):=
       \max\{\ord(\sigma)+1,\ord(\tau)\}.
\]
The symbol $o$ is the \emph{ground type}. Arrows associate to the
right. Terms consist of typed variables,
typed constants, and application $tu$, which associates to the left.
A typing context $\Gamma$ assigns types to finitely many variables.
Each constant $c$ has a type $\mathrm{type}(c)$ fixed by the
signature. The judgment $\Gamma\vdash t:\tau$ says that $t$ has
type $\tau$ under $\Gamma$, and is generated by the rules
\[
 \frac{x:\tau\in\Gamma}{\Gamma\vdash x:\tau},
 \qquad
 \frac{\mathrm{type}(c)=\tau}{\Gamma\vdash c:\tau},
 \qquad
 \frac{\Gamma\vdash t:\sigma\to\tau\qquad
       \Gamma\vdash u:\sigma}
      {\Gamma\vdash tu:\tau}.
\]
A term is \emph{ground} if it has type $o$, and \emph{closed} if it
contains no variables. For a term $t:\tau$, write
$\ord(t):=\ord(\tau)$.
There are no lambda abstractions, tuple constructors, or built-in data
operations in the term syntax.
\defend
\end{definition}

\paragraph*{Example.}
The types $o\to o$, $(o\to o)\to o$, and
$((o\to o)\to o)\to o$ have orders $1,2,3$.
In particular, order counts nested use of functions as arguments; it
does not count the number of arguments.
The type $o\to o\to o$ still has order one.
If $F:\sigma\to\tau\to o$ and $u:\sigma$, then $Fu:\tau\to o$
is a well-typed partial application: it still expects an argument of
type $\tau$.
Groundness and closedness are different properties: a variable $x:o$
is ground but not closed, while a constant $a:o\to o$ is closed
but not ground. In a context containing $x:o$, the term $a x$ is
well typed and ground. The term $x a$ is not well typed because $x$
has ground type rather than a function type.

Every simple type has a unique form
$\tau_1\to\cdots\to\tau_\ell\to o$, with $\ell\geq0$.
Substitution $t[u_1/x_1,\ldots,u_\ell/x_\ell]$ is the simultaneous
replacement of the indicated variables by same-typed terms.
As the term syntax contains no binders, it involves no variable capture.
Substitution preserves types by induction on a typing derivation.

\begin{definition}[Schemes]\label{def:schemes}
A nondeterministic recursion scheme consists of a finite ranked terminal
alphabet, finitely many typed nonterminals, a start nonterminal $S:o$,
and finitely many rules
\[
 F x_1\cdots x_\ell\longrightarrow t.
\]
Terminals and nonterminals are the constants of the applicative calculus.
Here $F:\tau_1\to\cdots\to\tau_\ell\to o$, the parameters are distinct,
and $x_1:\tau_1,\ldots,x_\ell:\tau_\ell\vdash t:o$ under the
fixed terminal and nonterminal signature.
In particular, $t$ has no variables other than these parameters.
Formal parameters are local to each rule and may be renamed when needed.
A terminal of arity $d$ has type $o^d\to o$, where $o^d$ abbreviates
$d$ separate arguments; for $d=0$, this is the type $o$.
Several rules for $F$ are allowed.
The order of the scheme is the maximum type order of its nonterminals.
\defend
\end{definition}

\paragraph*{Example.}
The word scheme
\[
 S\to F\,\END,\qquad
 Fz\to z,\qquad
 Fz\to a(F(bz))
\]
has $F:o\to o$, unary terminals $a,b$, and nullary $\END$.
It generates $a^n b^n$ for $n\geq0$, with $\END$ omitted from the
word. The rules for $F$ are fixed even though $n$ is unbounded.
For $n=2$, the generation proceeds as follows. The last column is the
term still to be processed after the displayed output prefix.
\begin{center}
\begin{tabular}{@{}lll@{}}
\toprule
Choice & Output so far & Remaining term \\
\midrule
Start with $F\,\END$ & $\eps$ & $F\,\END$ \\
Use the recursive rule & $a$ & $F(b\,\END)$ \\
Use the recursive rule again & $aa$ & $F(b(b\,\END))$ \\
Use $Fz\to z$ & $aa$ & $b(b\,\END)$ \\
Read the remaining terminals & $aabb$ & $\END$ \\
\bottomrule
\end{tabular}
\end{center}
Each use of the recursive rule emits one $a$ and adds one $b$ to the
argument of $F$. When the rule $Fz\to z$ is chosen, that argument
supplies the remaining $b$'s. The operational semantics below makes
this description precise.

\subsection{Outside-in finite-output semantics}

\begin{definition}[Head steps and finite outputs]\label{def:semantics}
For closed ground terms, a head step is
\[
 F u_1\cdots u_\ell\ \longrightarrow_h\
 t[u_1/x_1,\ldots,u_\ell/x_\ell]
\]
for a chosen rule $F x_1\cdots x_\ell\to t$.
No argument $u_i$ is evaluated as a precondition.
Write $t\Downarrow T$ for the least relation given by
\[
 \frac{t\longrightarrow_h t'\qquad t'\Downarrow T}
      {t\Downarrow T},
 \qquad
 \frac{t_1\Downarrow T_1\ \cdots\ t_d\Downarrow T_d}
      {a\,t_1\cdots t_d\Downarrow a(T_1,\ldots,T_d)}.
\]
For $d=0$, the second rule has no premises.
For a scheme $G$ with start nonterminal $S$, its generated language
of finite trees is
$L_{\mathrm{tree}}(G):=\{T:S\Downarrow T\}$.
\defend
\end{definition}

The word \emph{least} requires a finite derivation of the judgment.
For example, $\Omega:o$ with $\Omega\to\Omega$ has no finite output.
At a terminal head, the children are evaluated independently by the
second rule. Within an argument of a nonterminal, there is no separate
evaluation step before substitution. These observations are exactly the
outside-in behavior needed below.

\paragraph*{Example: duplication does not share a choice.}
Let $A:o$ have the rules $A\to a\,\END$ and $A\to b\,\END$, and let
$D:o\to o$ have $Dz\to\br\,z\,z$.
Then $D A\longrightarrow_h\br\,A\,A$ can generate
$\br(a(\END),b(\END))$.
The two copies of $A$ may choose different rules. Under IO evaluation,
$A$ would first be reduced to a single ground tree; duplicating that
result would give identical children. Similarly, two copies of a closed
deterministic term such as $a(b(\END))$ always have the same output.
This distinction motivates the committed selector in
Section~\ref{sec:codes}.

\begin{definition}[Word languages and the classes $\W_j,\T_j$]
\label{def:classes}
A word scheme uses only unary terminals from an alphabet $\Sigma$
and a fresh nullary terminal $\END$. For such a scheme $G$ with start
nonterminal $S$, define its word language by
\[
 L(G):=\{a_1\cdots a_n\in\Sigma^*:
 S\Downarrow a_1(a_2(\cdots a_n(\END)\cdots))\}.
\]
For $n=0$, the displayed output tree is $\END$, and the generated
word is $\eps$. The terminal $\END$ is never part of a generated
word.
Let $\W_j$ be the word languages of such schemes of order at most $j$.
Let
\[
 \T_j:=
 \{\{\pre(T):T\in L_{\mathrm{tree}}(G)\}:
                   G\text{ has order at most }j\}.
\]
\defend
\end{definition}

All terminal alphabets and schemes are finite and fixed.
In a membership problem for $L(G)$, only the candidate word is input.
In a membership problem for a language in $\T_j$, the input specifies
the entire finite tree through its preorder encoding.

\paragraph*{Example.}
For the fixed word scheme above, $aabb$ and $\eps$ are members and
$aab$ is not. These are three queries about the same finite rule
system; changing the candidate word does not change the scheme.
The terminal $\END$ closes each output tree but is omitted from each
word query. In a preorder query for a tree language, all node labels,
including nullary ones, are part of the encoding.

\paragraph{Unrestricted schemes and the safe comparison class.}
For orientation, the usual syntactic safety condition assumes
\emph{homogeneous} types. The ground type is homogeneous, and
$\tau_1\to\cdots\to\tau_\ell\to o$ is homogeneous when all
$\tau_i$ are homogeneous and
$\ord(\tau_1)\geq\cdots\geq\ord(\tau_\ell)$.
In a rule's applicative right-hand side, a positive-order subterm
containing a lower-order formal parameter may occur only in function
position of a larger application
\citep[Definition~1.2]{BlumOng2009}.
For example, with $G:o\to o$, $H:(o\to o)\to o$, and
$f:o\to o\to o$, the rule fragment $Gx\to H(fx)$ violates this
restriction: $fx$ has order one, contains the ground parameter $x$,
and is passed as an argument to $H$. Here $G,H,f$ are constants;
$x$ is the rule parameter.

We impose only simple typing, not the additional syntactic safety
condition. The word \emph{unsafe} denotes this unrestricted class; it
does not assert that each member is inherently unsafe.
For the comparison in Corollary~\ref{cor:noncsl}, an equivalent
operational description suffices: the union of safe higher-order word
languages is the union of languages recognized by ordinary
\emph{one-way} iterated pushdown automata over all finite orders
\citep{DammGoerdt1986,Ong2015}.
Thus no syntactic safety judgment is assumed in any typing or
simulation lemma below.

\subsection{Ordinary native stacks}\label{sec:native}

\begin{definition}[Native stack operations]\label{def:native}
Fix a finite work alphabet $\Gamma_{\mathrm{nat}}$ and a symbol
$\bot\notin\Gamma_{\mathrm{nat}}$.
A native order-one word has the form $\bot w$, with
$w\in\Gamma_{\mathrm{nat}}^*$,
where $\bot$ is a permanent bottom symbol and the top is on the right.
For $j\geq2$, an order-$j$ stack is a nonempty finite list of
order-$(j-1)$ stacks, with its top component first.
Operations act along the unique active path of first components.
For $\gamma\in\Gamma_{\mathrm{nat}}$, the level-one operations are
\[
  \push{1}(\gamma):\bot w\mapsto\bot w\gamma,
  \qquad
  \pop{1}:\bot w\gamma\mapsto\bot w.
\]
The bottom $\bot$ cannot be popped or rewritten.
For $i\geq2$, at the active order-$i$ stack,
\[
 \push{i}:S::A\mapsto S::S::A,\qquad
 \pop{i}:S::S'::A\mapsto S'::A.
\]
A higher-level pop is undefined on a singleton list.
The machine may test the exposed order-one symbol. If that symbol
belongs to $\Gamma_{\mathrm{nat}}$, it may also rewrite it to another
symbol of $\Gamma_{\mathrm{nat}}$.
There are no collapse links or operations on inaccessible components.
\defend
\end{definition}

\paragraph*{Example.}
Let $u,v,w$ be native work letters. At order two, the operations can
be followed one at a time:
\[
\begin{aligned}
 [\bot uv]
 &\xrightarrow{\push{2}}[\bot uv,\bot uv]
 \xrightarrow{\pop{1}}[\bot u,\bot uv]\\
 &\xrightarrow{\push{1}(w)}[\bot uw,\bot uv]
 \xrightarrow{\pop{2}}[\bot uv].
\end{aligned}
\]
The first word is active, and its rightmost symbol is exposed.
The lower word is unchanged while the active copy is edited.
At order three, starting from $[\,[\bot uv,\bot w]\,]$,
$\push{3}$ produces
\[
 [\,[\bot uv,\bot w],\,[\bot uv,\bot w]\,].
\]
It copies the whole order-two list, including its older word $\bot w$.
A subsequent $\pop{1}$ changes only the first word of the first
list, from $\bot uv$ to $\bot u$.

\begin{definition}[Native stack machines]\label{def:native-machine}
For fixed $k\geq1$, a native order-$k$ stack machine has a finite
control set $\States$, a fixed native alphabet, a designated initial
configuration, and a finite
instruction table. An instruction has the form
$(q,\gamma,\theta,q')$, where $q,q'\in\States$,
$\gamma\in\Gamma_{\mathrm{nat}}\cup\{\bot\}$, and $\theta$ is
one of the native operations above of level at most $k$, or identity.
A configuration is a pair $(q,S)$ of a control state and a native
order-$k$ stack. Such an instruction gives a step
\[
 (q,S)\longrightarrow(q',\theta(S))
\]
precisely when the exposed symbol of $S$ is $\gamma$ and
$\theta(S)$ is defined. Several instructions may have the same
control state and exposed-symbol guard.
\defend
\end{definition}

Matching a guard and having a defined stack operation are separate
conditions. For example, the same exposed word can occur in a
singleton order-two stack and in a stack with two components;
$\pop{2}$ is defined only in the latter.
Concretely, both $[\bot u]$ and $[\bot u,\bot v]$ expose $u$,
but $\pop{2}$ has no successor on the first stack and gives
$[\bot v]$ on the second.
Finite instruction sequences can be implemented by fresh control
states. A \emph{macro} is a finite control subprogram with designated
entry and return states. Control can leave a macro only through a return
state. A macro may contain loops: its finite description does not bound
the number of iterations.

\paragraph{Globals are not stack fields.}
Definition~\ref{def:pool-machine} adds global registers to this model.
Native operations leave their values unchanged; separate instructions
update them. In particular, a native pop restores structural data but
does not restore an earlier register vector.
Section~\ref{sec:compilation} implements these machine semantics in the
pure calculus.

\section{Fixed source automata}\label{sec:source}

Our source of hardness is a fixed word language recognized by a two-way
automaton. The automaton is fixed once its storage order is chosen;
only its input word varies. We first specify the native model used in
the construction, and then obtain complete languages for this model
from Engelfriet's characterization.

\paragraph{Two-way source automata.}
A \emph{source automaton} $A$ is a nondeterministic native stack
machine as in Definition~\ref{def:native-machine}, equipped with one
read-only two-way input head. Its input alphabet is $\Sigma$, its
finite work alphabet is $\Gamma_A$, and its initial control state
and stack are denoted by $q_A^0$ and $S_A^0$.
Choose distinct endmarkers $\vdash,\dashv$ outside
$\Sigma\cup\Gamma_A\cup\{\bot\}$.
For an input $x=x_1\cdots x_n$, the tape contains
$\vdash x_1\cdots x_n\dashv$, with positions
$0,1,\ldots,n+1$. A configuration is a triple $(q,S,h)$,
where $q$ is a control state, $S$ is a native stack, and
$h\in\{0,\ldots,n+1\}$ is the input-head position.
The initial configuration is $(q_A^0,S_A^0,0)$.

A transition has guards for the scanned input symbol and the exposed
native symbol. It performs one native operation or identity, changes
the control state, and moves the input head by $-1$, $0$, or $1$.
It is enabled only if its guards match, its storage operation is
defined, and its head move remains between the endmarkers.
Acceptance means that some finite path reaches a designated accepting
state. Write $L(A)$ for the accepted language. We use source automata
whose initial stack $S_A^0$ is a singleton at every level above one,
with sole order-one word $\bot u_A$, where
$u_A\in\Gamma_A^*$ is fixed independently of the input.

\begin{example}[A two-way source computation]\label{ex:source-run}
Take input alphabet $\Sigma=\{0,1\}$, work letters $u,v$, and native
order two. Consider an automaton with initial state $q_0$, initial
stack $[\bot]$, and accepting state $q_{\rm acc}$. On input $01$,
the four tape positions are
\[
\begin{array}{c|cccc}
\text{position} & 0 & 1 & 2 & 3\\
\hline
\text{symbol} & \vdash & 0 & 1 & \dashv.
\end{array}
\]
The following table gives a run, one configuration per row. Each row
except the last specifies a transition that tests the scanned symbol
in that row and the exposed symbol of its displayed native stack.
It then performs the indicated storage operation, moves the head,
and enters the state in the next row.
Here identity leaves the native stack unchanged.
\begin{center}
\begin{tabular}{@{}llllr@{}}
\toprule
State & Head (symbol) & Native stack & Storage operation & Head move\\
\midrule
$q_0$ & $0$ ($\vdash$) & $[\bot]$ & identity & $+1$\\
$q_1$ & $1$ ($0$) & $[\bot]$ & $\push{1}(u)$ & $+1$\\
$q_2$ & $2$ ($1$) & $[\bot u]$ & identity & $-1$\\
$q_3$ & $1$ ($0$) & $[\bot u]$ & $\push{2}$ & $0$\\
$q_4$ & $1$ ($0$) & $[\bot u,\bot u]$ & rewrite $u$ to $v$ & $+1$\\
$q_5$ & $2$ ($1$) & $[\bot v,\bot u]$ & $\pop{2}$ & $0$\\
$q_{\rm acc}$ & $2$ ($1$) & $[\bot u]$ & -- & --\\
\bottomrule
\end{tabular}
\end{center}
The move from $q_2$ to $q_3$ returns the head to the first input
letter, so the transition from $q_3$ checks $0$ again. The tape
itself never changes. The push from $q_3$ to $q_4$ saves
a word while the head is at position $1$. The later pop restores
that word while the head stays at position $2$. Thus a work-stack
restoration does not restore an old input-head position.

The guards and definedness conditions have separate roles. On input
$00$, the displayed transition from $q_2$ is unavailable because its
input guard requires the symbol $1$. At the displayed configuration
with control $q_3$, a $\pop{2}$ instruction would be undefined because
the stack has only one word. At the initial configuration, a head
movement of $-1$ would be forbidden because the head is already at
the left endmarker.

To illustrate nondeterminism, also give $q_3$ a transition with the
same guards, identity storage operation, and head movement $0$, leading
to a nonaccepting state $q_{\rm dead}$ with no outgoing transitions.
That choice gets stuck, but $01$ is still accepted because the displayed
run reaches $q_{\rm acc}$. Acceptance does not require the head to
finish on the right endmarker. These instructions and states are fixed;
only the word on the read-only tape is an input to the automaton.
\end{example}

This example describes the operational model. The source automata for
the hardness proof are obtained from the following characterization.

\paragraph{The external characterization.}
Engelfriet's storage $P^k$ uses labelled cells at every level:
a higher-level cell contains a label and a lower-level store.
For example, the labelled order-two store $[(\alpha,[u,v])]$
has one cell with label $\alpha$ and lower store $[u,v]$, written
with its top letter $u$ first.
The label belongs to the higher-level cell, in addition to the letters
of its lower store. Native stacks have only the nested lists and their
bottom-level words, so these extra labels must be represented there.
Appendix~\ref{app:normalization} defines these labelled stores and
proves that their operations can be implemented on native stacks of
the same order. The characterization itself is the following one-head
specialization.

\begin{proposition}[Engelfriet's two-way characterization]
\label{prop:engelfriet}
For $k\geq2$, let $2\mathrm{N}(1)\text{-}P^k$ be the class of languages
accepted by one-head two-way nondeterministic automata with labelled
storage $P^k$. Then
\[
 2\mathrm{N}(1)\text{-}P^k
 =\bigcup_{d>0}\DTIME\bigl(\exp_{k-1}(d n^2)\bigr).
\]
\end{proposition}

This is the one-head case of \citet[Theorem~3.3]{Engelfriet1991}.
The corrigendum \citep{Engelfriet2019} changes the treatment of
alternation and retains this nondeterministic result.
The endmarker, starting-position, and finite-acceptance conventions
above agree with the characterization up to finite-control changes.

\begin{lemma}[A fixed complete source]\label{lem:fixed-source}
For every $k\geq2$, there is a fixed native order-$k$ source automaton
$A_k$ whose language is $\EXP{k-1}$-complete under deterministic
logspace many-one reductions.
\end{lemma}
\begin{proof}
Put $j=k-1$. Use a fixed explicit encoding of deterministic Turing
machines, and consider
\[
 H_j:=\{\langle M,z,1^t\rangle:
       M\text{ accepts }z\text{ within }\exp_j(t)\text{ steps}\}.
\]
For example, $\langle M,01,1^3\rangle$ belongs to $H_1$ exactly when
$M$ accepts $01$ within eight steps. Replacing $1^3$ by $1^4$ permits
sixteen steps, without changing $M$ or $01$. For $H_2$, the clock
$1^3$ permits $256$ steps. In each case the machine description is
part of the input to one fixed recognizer for $H_j$.
Malformed encodings are rejected. If the encoded input has length
$\ell$, then $t\leq\ell$. A fixed universal simulator, including
its timeout counter, decides this language in time
\[
 \bigl(\ell+\exp_j(t)\bigr)^{O(1)}
 \leq \exp_j(C\ell)
\]
for a constant $C$ depending only on $j$ and the encoding.
Indeed, a binary counter for $\exp_j(t)$ steps has
$\exp_{j-1}(t)+1$ bits; for fixed $j$, constructing and updating
it takes polynomial time in $\ell+\exp_j(t)$.
Thus $H_j$ belongs directly to
$\DTIME(\exp_j(d\ell^2))$ for a suitable constant $d$.

For hardness, let $L\in\EXP{j}$, and fix a deterministic decider
$M_L$ for $L$. Choose a fixed integer-valued polynomial $p_L$
large enough that $M_L$ runs in time $\exp_j(p_L(n))$.
The map
\[
 z\longmapsto\langle M_L,z,1^{p_L(|z|)}\rangle
\]
is a logspace reduction to $H_j$: its unary clock can be output
using logarithmic-space counters. Hence $H_j$ is
$\EXP{j}$-complete.

Proposition~\ref{prop:engelfriet} supplies a fixed labelled
$P^k$-automaton for $H_j$.
Lemma~\ref{lem:labelled-normalization} converts it to a native
order-$k$ automaton with the same language, one input head, and the
initial-stack form specified above. This is the required $A_k$.
\end{proof}

All source automata used from this point onward are native. In
particular, each source transition already uses a primitive native
operation or identity; the labelled-store representation is confined to
Appendix~\ref{app:normalization}.

We will also use the following standard upper bound. A control-state
reachability instance specifies a finite native instruction table,
an explicit initial configuration, and a target control state. The
question is whether some finite path reaches that state; no input
tape is part of this native system.

\begin{proposition}[Native reachability]\label{prop:reachability}
For fixed $k\geq2$, control-state reachability in a nondeterministic
native order-$k$ pushdown system is decidable in
$\EXP{k-1}$ time in the size of the system and its explicit initial
configuration.
\end{proposition}

This deterministic-time bound for nondeterministic systems is stated in
\citet[Section~3.5]{HagueOng2008}; it also follows from the iterated
pushdown results of \citet{Engelfriet1991}. It is the ordinary
reachability bound, with no universal branching. A finite initial word
may equivalently be installed by a linear number of additional control
states before the reachability computation starts.

\paragraph*{Example.}
For work letters $u,v$, an order-two system can start from
$(q_0,[\bot u])$ and have
three successive instructions that push at level two, rewrite the
active $u$ to $v$, and pop at level two:
\[
\begin{aligned}
 (q_0,[\bot u])
 &\longrightarrow(q_1,[\bot u,\bot u])
 \longrightarrow(q_2,[\bot v,\bot u])\\
 &\longrightarrow(q_3,[\bot u]).
\end{aligned}
\]
Here $q_3$ is reachable even though the final native stack equals
the initial one. The question concerns the control state reached by
the path, and the stack is the storage used along that path.

\section{Pools of names and a conservation principle}
\label{sec:conservation}

We specify the machine interface used by both the simulation and its
compilation. Its data operations select and copy names, but cannot
compare them, test pool sizes, or recover a number from an encoded name.

\begin{definition}[Pools and selection]\label{def:pools}
A \emph{name} is a positive integer. A \emph{pool} is a finite list of
occurrences of names. Its size $|p|$ counts occurrences, whereas its
support $\supp(p)$ is the set of names that occur in it. A pool register
is a fixed slot holding such a list.
Selection nondeterministically chooses one existing occurrence and does
not remove it. Selection from an empty pool has no successor.
\defend
\end{definition}

\paragraph*{Example.}
For $p=[1,1,3]$, we have $|p|=3$ and $\supp(p)=\{1,3\}$.
Selecting name $1$ leaves $p$ unchanged, so the next selection may
again choose $1$, or may choose $3$. The pool $[3,1]$ admits the same
selected names, although its size is only two. Thus size counts
occurrences, support records available names, and selection leaves the
pool unchanged.

We retain lists, including their order and
repeated occurrences, because they have a direct implementation in the
typed calculus. The program will not inspect either list positions or
name equality.

\subsection{Machine and output conventions}

Fix a finite alphabet $\Lambda$ of literal output letters and two fresh
letters $a,b\notin\Lambda$. The codeword of name $i\geq1$ is
\[
 \beta(i):=a^i b.
\]
A name-emitting instruction outputs this whole codeword; a
literal-emitting instruction outputs a letter of $\Lambda$. Codewords
are nonempty and are uniquely delimited by their final $b$. When a
sequence of names is emitted, its codewords are concatenated in that
sequence's order.

\paragraph*{Example.}
The first three codewords are $\beta(1)=ab$, $\beta(2)=aab$, and
$\beta(3)=aaab$. Emitting the name sequence $1,1,3$ therefore outputs
$\beta(1)\beta(1)\beta(3)=ab\,ab\,aaab$; the spaces displayed here
only separate codewords. The two occurrences of name $1$ give two
copies of the same codeword.

\begin{definition}[Native pool machines]\label{def:pool-machine}
A \emph{native pool machine} $M$ consists of a native order-$k$
stack machine, with $k\geq2$, together with a fixed number $s\geq1$
of pool registers $R_1,\ldots,R_s$ and one
\emph{name-code register} $\kappa$. Its configuration is
$(q,S,\mathbf r,\kappa)$, where $q$ is a control state, $S$ is the
native stack, $\mathbf r=(r_1,\ldots,r_s)$ is the full vector of pool
values, and $\kappa$ is a positive integer. Initially the native stack
and control are fixed, every pool is empty, and $\kappa=1$.

As in Definition~\ref{def:native-machine}, a transition has a control
state and an exposed native-symbol guard. Its instruction is one row
of the following table, with fixed register indices $i,j$ and, when
applicable, a fixed literal $\sigma\in\Lambda$.
\begin{center}
\small
\begin{tabular}{@{}p{.26\linewidth}p{.68\linewidth}@{}}
\toprule
Instruction & Effect upon a successful transition \\
\midrule
Native operation $\theta$ & Replace $S$ by $\theta(S)$, if defined. \\
Clear or copy & Set $r_i$ to the empty pool, or set $r_j$ to the current value of $r_i$. \\
Select and append & Select a name $d$ from $r_i$ and append one occurrence of $d$ to $r_j$. \\
Select and emit & Select a name $d$ from $r_i$ and output $\beta(d)$. \\
Reset or advance code & Set $\kappa:=1$, or set $\kappa:=\kappa+1$. \\
Append current name & Append one occurrence of $\kappa$ to $r_i$. \\
Emit current code & Output $\beta(\kappa)$. \\
Emit a literal & Output $\sigma$. \\
Finish & Terminate successfully, without further output. \\
\bottomrule
\end{tabular}
\end{center}
All components not explicitly changed in the table are preserved.
In particular, native operations preserve both $\mathbf r$ and
$\kappa$, and every other instruction preserves the native stack.
Copying a pool copies its value; later updates to either register do
not change the other one.
Identity is allowed as a native operation. The next control state is
entered only if the instruction succeeds; an undefined native operation
or an empty selection pool gives no successor. Several guarded
transitions may be enabled, providing nondeterministic choice.
There are no other guards or data operations. In particular, the
machine cannot inspect the numerical value of $\kappa$, compare names,
or assign a selected name to $\kappa$.
\defend
\end{definition}

The finite instruction table, including its control states, is called
the \emph{pool program}. The pools and $\kappa$ are \emph{global}.
Their values are not stored in the native stack, and every native
push or pop leaves their current values unchanged.
The deterministic code constructors that
implement reset and advance are given in Section~\ref{sec:codes}.
Write $\Out(M)\subseteq(\Lambda\cup\{a,b\})^*$ for the set of words
output by finite executions of $M$ that reach \emph{finish}.

\paragraph*{Example.}
Suppose two pool registers have values $r_1=[1,1,3]$ and
$r_2=[\,]$. Selecting $1$ from the first register and appending it to
the second gives $r_2=[1]$; selecting $3$ next gives $r_2=[1,3]$.
Throughout these instructions, $r_1$ remains $[1,1,3]$.
Now copy the second register into the first and clear the second.
The resulting values are $r_1=[1,3]$ and $r_2=[\,]$: clearing one
register does not alter the value copied into the other. A subsequent
native push or pop preserves both current pool values.

\subsection{Generations and partitions}

The simulation uses six pool registers. Three current registers are
named $P_H,P_T,P_R$, and three scratch registers are named
$P'_H,P'_T,P'_R$. Write
$\mathbf p=(p_H,p_T,p_R)$ for the current pool values; this triple,
called a \emph{generation}, is distinct from the full six-pool vector
$\mathbf r$. Set
\[
 \names(\mathbf p):=\supp(p_H)\cup\supp(p_T)\cup\supp(p_R),
 \qquad
 \cnt(\mathbf p):=(|p_H|,|p_T|,|p_R|).
\]
The first map forgets multiplicities and locations; the second records
only the three pool sizes.

Fix $N\geq1$. In the construction of Section~\ref{sec:protocol},
initialization supplies precisely the names in $[N]$; no new name is
introduced after that phase. Let $\Part_N$ be the set of triples of pools over
$[N]$ in which every name occurs exactly once across the three pools.
We call these \emph{partition generations}. In particular,
$\cnt(\mathbf p)$ has total $N$ for $\mathbf p\in\Part_N$.
The initial generation is $([\,],[\,],[1,\ldots,N])$, and the scratch
pools are empty.

\paragraph*{Example.}
For $N=3$, the generation $([1,2],[\,],[3])$ is a partition
generation and has counter triple $(2,0,1)$. The generation
$([1,1],[\,],[3])$ has the same counter triple but is not a
partition: name $1$ occurs twice and name $2$ is absent. Consequently,
the counter triple alone does not tell us whether all names are
present.

A \emph{regeneration} replaces a current generation by the following
three stages:
\begin{enumerate}
\item Clear all scratch pools.
\item Make exactly $N$ selections from the old current pools,
  appending each selected name to one scratch pool. Do not select from
  scratch pools or change a current pool during this stage.
\item Copy the three scratch values into the corresponding current
  registers, then clear the scratch registers.
\end{enumerate}
The last stage is the \emph{commit}. Its copies can be sequential:
none of the overwritten old values is used again. Generations are
observed before a regeneration or after its entire commit, not between
these copies. Every committed generation has exactly $N$ occurrences,
even when repetitions have lost some names. In the simulation program,
there is no other source of names after initialization: the code
register is no longer used, and all pool changes follow this
regeneration discipline.

\paragraph*{Example.}
Start with current generation $([1,2],[\,],[3])$ and $N=3$.
Clear the scratch pools, then select the names $2,1,3$ in that order,
appending each to the scratch pool with the same label as its source.
The scratch values evolve as follows; their displayed order is $H,T,R$.
\begin{center}
\begin{tabular}{@{}lll@{}}
\toprule
Step & Selection & Scratch values \\
\midrule
After clearing & None & $([\,],[\,],[\,])$ \\
First & $2$ from $P_H$ & $([2],[\,],[\,])$ \\
Second & $1$ from $P_H$ & $([2,1],[\,],[\,])$ \\
Third & $3$ from $P_R$ & $([2,1],[\,],[3])$ \\
\bottomrule
\end{tabular}
\end{center}
The old current generation remains $([1,2],[\,],[3])$ during all
three selections. The commit installs $([2,1],[\,],[3])$ as the
current generation and clears the scratch pools. This regeneration
preserves every name and every counter value, while changing the order
of the occurrences in the $H$-pool.

An \emph{audit} repeatedly selects from the current pools and emits the
selected names' codewords, without changing any pool. After decoding
these codewords, its possible name sequences are exactly
\[
                         \names(\mathbf p)^*.
\]
Indeed, every selected name belongs to this support, and nondestructive
selection permits every finite sequence over the support, including
the empty sequence. An audit is \emph{full} when its name sequence
contains every member of $[N]$ at least once, and \emph{partial}
otherwise. For a committed generation, a full audit is possible exactly
when $\mathbf p\in\Part_N$: its total size is already $N$.
The audit is generated output, not a test performed by the machine.

\begin{lemma}[Backward conservation]\label{lem:conservation}
If a finite sequence of regenerations starts in $\Part_N$ and ends
in $\Part_N$, then every generation in the sequence lies in
$\Part_N$, and each regeneration selects every old name exactly once.
\end{lemma}
\begin{proof}
Let $\mathbf p_0,\ldots,\mathbf p_\ell$ be its successive generations.
A new occurrence can only be selected from the old current pools, so
\[
 [N]=\names(\mathbf p_0)\supseteq\names(\mathbf p_1)
 \supseteq\cdots\supseteq\names(\mathbf p_\ell)=[N].
\]
Every generation therefore contains all $N$ names. Since its total
size is $N$, each name occurs once. Producing such a generation by
exactly $N$ selections also requires selecting every old name once.
\end{proof}

Consequently, a full final audit forces every preceding generation to
be a partition generation. The lemma also applies locally, between two
partition generations, without any assumption about a later audit.
It does not claim that an arbitrary execution starting in $\Part_N$
stays there.

\begin{example}[Why repetition is detected later]\label{ex:repetition}
Change the first selection in the preceding regeneration from $2$ to
$1$. The selected sequence is now $1,1,3$, and the committed
generation is $([1,1],[\,],[3])$. It still has three occurrences and
counter triple $(2,0,1)$, but name $2$ has disappeared.
All later names must descend from the current occurrences, so no later
audit can emit name $2$. An audit started at this generation may emit
the name sequence $1,3,1$, but cannot emit $1,2,3$.
The missing name cannot be recovered by performing further
regenerations. This is the obstruction used by a full final audit.
\end{example}

\subsection{Exact bounded-counter instructions}

For distinct labels $i,j\in\{H,T,R\}$, define $\Move(i,j)$ as a
regeneration whose first selection goes from old $P_i$ to scratch
$P'_j$. Every remaining selection chooses an old current pool and
appends to the scratch pool with the same label.
Define $\Zero(i)$ as a regeneration in which all selections preserve
their pool label, but no selection is made from old $P_i$.
The finite programs enforcing exactly $N$ selections are supplied in
the next section. No pool-size test is part of either program.

\begin{example}[A move with and without name loss]\label{ex:move-comparison}
Again take $N=3$ and current generation $([1,2],[\,],[3])$.
Consider two executions of $\Move(H,T)$. Both first select name $1$
from old $P_H$ and append it to $P'_T$. For the second selection,
choose either $2$ or $1$ from old $P_H$ and append it to $P'_H$.
Finally select $3$ from old $P_R$ and append it to $P'_R$, then commit.
\begin{center}
\begin{tabular}{@{}lll@{}}
\toprule
Selected names & Resulting generation & Counter triple \\
\midrule
$1,2,3$ & $([2],[1],[3])$ & $(1,1,1)$ \\
$1,1,3$ & $([1],[1],[3])$ & $(1,1,1)$ \\
\bottomrule
\end{tabular}
\end{center}
The second selection is allowed in both executions: the first
selection did not remove name $1$ from the old $H$-pool.
Both executions have the desired effect on the three sizes, but only
the first has a partition endpoint. The second loses name $2$ and,
as in Example~\ref{ex:repetition}, cannot be followed by a full audit.
The endpoint condition
in the next lemma will exclude such losses.
\end{example}

For each of these counter-instruction labels $\mu$, use two relations.
For counter triples $\nu,\nu'\in\N^3$, write
$\nu\xrightarrow{\mu}\nu'$ for its \emph{ideal counter effect}:
$\Move(i,j)$ is enabled exactly when $\nu_i>0$, and subtracts one
from coordinate $i$ while adding one to coordinate $j$;
$\Zero(i)$ is enabled exactly when $\nu_i=0$, and changes nothing.
The third coordinate of a move is unchanged. Coordinates are indexed
by $H,T,R$. For generations, write
$\mathbf p\xRightarrow{\mu}\mathbf p'$ when the corresponding
regeneration can complete with these endpoints, making its prescribed
$N$ selections. This second relation does not require the endpoints
to be partitions.

\begin{lemma}[Counter correctness between partitions]\label{lem:counter}
For $\mathbf p\in\Part_N$, an instruction label $\mu$, and a counter
triple $\nu'$,
\[
 \cnt(\mathbf p)\xrightarrow{\mu}\nu'
 \quad\Longleftrightarrow\quad
 \exists\mathbf p'\in\Part_N:\quad
 \mathbf p\xRightarrow{\mu}\mathbf p'
 \ \text{ and }\ \cnt(\mathbf p')=\nu'.
\]
\end{lemma}
\begin{proof}
For the right-to-left implication, Lemma~\ref{lem:conservation} makes
the regeneration select every old name exactly once. In a move, its
first selected name changes label from $i$ to $j$, and all other
names retain their labels. In a zero instruction, all names retain
their labels; selecting all names without using $P_i$ is possible
only when $p_i$ is empty. Conversely, if the ideal move is enabled,
choose any name of $p_i$ first, then enumerate the other names once.
If the ideal zero instruction is enabled, enumerate all names once
from the permitted pools.
\end{proof}

These are existential choices of selections, not an enumeration
operation available to the program. Pool order does not affect the
counter meaning, and the lemma does not prescribe the output lists'
order.

\paragraph*{Example: why a zero instruction needs a partition endpoint.}
Start once more with $([1,2],[\,],[3])$.
The program for $\Zero(H)$ cannot select from $P_H$, but it can select
name $3$ from old $P_R$ on each of its three iterations. Each
selection appends to $P'_R$, so the program can commit and return
$([\,],[\,],[3,3,3])$ even though the initial $H$-pool was nonempty.
This endpoint has lost names $1$ and $2$. It is not a partition,
and no later full audit is possible by Lemma~\ref{lem:conservation}.
Thus the program itself performs no zero test; the lemma gives an
exact zero instruction between partition endpoints.

\section{Internalizing a two-way input tape}
\label{sec:simulation}

Fix a native order-$k$ source automaton $A$, with
$k\geq2$, as defined in Section~\ref{sec:source}. Its input alphabet is
$\Sigma$, its work alphabet is $\Gamma_A$, and its initial state and
stack are $q_A^0,S_A^0$. The initial stack has a singleton at every
higher level and word $\bot u_A$, where $u_A\in\Gamma_A^*$ is fixed.
Fix an input $x=x_1\cdots x_n$ and an integer $N\geq1$. They are
initialization data, not part of the finite pool program. For faithful
simulations in the reduction we choose $N=n+1$.
The number $N$ is the total counter capacity: at each committed
generation, the three current pools together contain exactly $N$
occurrences.

\subsection{Replacing a native bottom by a data prefix}

Reserve pairwise distinct markers
$\bot,\Xmark,\Dmark,\Zmark,\vdash,\dashv$, all outside the source
work alphabet and input alphabet. By renaming work symbols, also make
$\Gamma_A$ disjoint from $\Sigma$.
Let $Q$ be any fixed native word prefix that starts with physical
bottom $\bot$, ends with $\Zmark$, contains no symbol of $\Gamma_A$, and has
no other occurrence of $\bot$ or $\Zmark$.
Define its \emph{prefix lifting} by
\[
 \iota_Q(\bot w):=Qw\quad(w\in\Gamma_A^*),\qquad
 \iota_Q([S_1,\ldots,S_m])
       :=[\iota_Q(S_1),\ldots,\iota_Q(S_m)]
\]
at every higher stack level. The marker $\Zmark$ is the
\emph{logical bottom} of the lifted source word.

Translate a source top-symbol guard $\bot$ to $\Zmark$, leaving
work-symbol guards unchanged. For a source primitive $\theta$,
write $\theta^{\Zmark}$ for the same native operation, except that
level-one pop and rewrite are permitted only when the exposed symbol
is a work letter in $\Gamma_A$, above $\Zmark$.
Higher-level pops retain their usual nonsingleton domain.
These restrictions are finite top-symbol guards. In particular, raw
native popping of the logical bottom is not an allowed source step.
The translated instruction is independent of the length and contents
of $Q$.

\begin{lemma}[Prefix lifting]\label{lem:prefix-lifting}
For every source native stack $S$, a source top-symbol guard holds on
$S$ if and only if its translated guard holds on $\iota_Q(S)$.
Moreover, source primitives commute with lifting:
\[
 \theta^{\Zmark}(\iota_Q(S))=\iota_Q(\theta(S)).
\]
The equality is between partial maps: either both sides are defined or
both are undefined.
\end{lemma}
\begin{proof}
For a word, pushing or rewriting a work letter and popping above the
logical bottom act on the same suffix $w$. If that suffix is empty,
the corresponding pop or rewrite is undefined on both sides. Higher
pushes duplicate corresponding components, and higher pops remove
corresponding components with the same nonsingleton condition.
The exposed symbol is unchanged except that an exposed $\bot$
becomes $\Zmark$, which proves the assertion about guards.
\end{proof}

Our data prefix is
\[
 Q_{N,x}:=\bot\Xmark^N\Dmark\,\dashv\,x_n\cdots x_1\,\vdash\Zmark.
\]
The top is on the right. Every word of a lifted source stack has the
form $Q_{N,x}w$, with $w\in\Gamma_A^*$, possibly empty.
Stripping $w$ and $\Zmark$ exposes $\vdash$; successive pops then
expose $x_1,x_2,\ldots,x_n,\dashv$. Stripping down to $\Dmark$ and
removing it exposes the independent \emph{counting block}
$\Xmark^N$. Lemma~\ref{lem:prefix-lifting} protects this entire prefix
from source operations, while the private copies below may consume it.

\paragraph*{Example.}
Take the binary input $x=01$ and capacity $N=3$. The data prefix is
\[
 Q_{3,01}=\bot\Xmark\Xmark\Xmark\Dmark\,\dashv\,1\,0\,\vdash\Zmark.
\]
A source word $\bot\gamma$, with $\gamma\in\Gamma_A$, is represented
by $Q_{3,01}\gamma$. Popping the work letter exposes $\Zmark$;
a further source pop is undefined, just as popping the source bottom
$\bot$ is undefined. To inspect a temporary copy of the stored input,
the reader will remove $\gamma$ and $\Zmark$, then encounter
$\vdash,0,1,\dashv$ in that order. The three $\Xmark$ symbols lie
below the tape and its delimiter, ready to count three selections on
a separate temporary copy.

\subsection{Private copies with finite return control}

A \emph{private call} executes
\[
                  \push{2};\ \text{body};\ \pop{2}.
\]
The body may use active-word operations, global instructions, and
balanced nested private calls. It performs no other operation at a
stack level above one. Source steps, source acceptance, and entry into
the audit phase are unavailable inside the body. All native operations in this call
mechanism are raw operations; they do not use the source logical-bottom
guards.

The reader may call a regeneration, and a regeneration calls no
private routine. Head-movement regenerations are invoked without an
enclosing reader. The maximum number of pending calls is therefore two.
Return addresses, the saved source state, and any remembered input
symbol or endmarker range over finite sets. Since at most two calls
are pending, this information can be stored in finite control.
One can extend the control states with these finite values, or use
a separate copy of each body for each calling context.
No return tags or unbounded return-address register are needed.
Unbounded loop iterations do not increase the number of pending calls:
each nested call returns before the next iteration starts.

\begin{lemma}[Private-copy restoration]\label{lem:private-copy}
Every completed private call restores its entry native stack
exactly and retains the global values produced by its body.
\end{lemma}
\begin{proof}
The active order-two stack changes as follows, where its first
component is active:
\[
 [v,\ldots]\ \longmapsto\ [v,v,\ldots]
 \ \longmapsto\ [v',v,\ldots]
 \ \longmapsto\ [v,\ldots].
\]
The body changes only the first word; any nested call has the same
property by induction on the bounded call depth. The final raw
$\pop{2}$ removes that word. Higher levels are unchanged, and native
operations do not restore saved global values.
\end{proof}

This restoration assertion is unconditional: it requires neither a
partition generation nor a successful later audit.

\begin{example}[A nested private copy]\label{ex:private-copy}
Suppose a reader has current word $v$ and saved entry word $w$, so
the top of the level-two list is $[v,w,\ldots]$. A regeneration
starts with $[v,v,w,\ldots]$, may consume its active copy down to
$\bot$, and returns to $[v,w,\ldots]$. The reader resumes at
exactly its former scan position. Its later return restores $w$.
Neither return restores an older pool vector.
\end{example}

\subsection{A regeneration makes exactly \texorpdfstring{$N$}{N} selections}

Implement either counter instruction of Lemma~\ref{lem:counter} on a
private word copy. Clear the scratch pools, strip the active copy until
$\Dmark$ is exposed, and pop $\Dmark$. While the exposed symbol is
$\Xmark$, make one permitted selection-and-append and then pop one
$\Xmark$. On exposing $\bot$, commit the scratch values and return.
A move uses a finite-control bit to distinguish its first selection
from the later label-preserving selections. A zero instruction always
uses its restricted label-preserving choices.

No other return is available, and no selection occurs at $\bot$.
Consequently, every completed regeneration makes exactly $N$
selections, whether or not it loses names. A failed selection cannot
commit or return. This is a loop guarded by native symbols, without
a numerical test on $N$.

\paragraph*{Example.}
For $N=3$, removing $\Dmark$ exposes $\bot\Xmark^3$.
Each selection is paired with one pop, so the active word becomes
\[
 \bot\Xmark^3\ \longmapsto\ \bot\Xmark^2
 \ \longmapsto\ \bot\Xmark\ \longmapsto\ \bot.
\]
Commit is reached after exactly three selections, even if their names
were $1,1,3$. The counting block enforces the number of occurrences;
the later full audit enforces preservation of distinct names. Returning
from this private call restores the word that contained the block.

The counting block and delimiter are present whenever a regeneration
is called. Source steps preserve $Q_{N,x}$. On its private copy the
reader below removes work symbols, $\Zmark$, and tape symbols
strictly above the right endmarker; it \emph{never pops $\dashv$}.
Thus it cannot reach $\Dmark$, even on a lossy execution with
incorrect counter values. Regeneration consumes the counting block
only on its own private copy, whose return restores the word at entry.

\subsection{Reading the current input symbol}

For an input position $0\leq h\leq n+1$ with $h\leq N$, the intended
head counters are
\begin{equation}\label{eq:head-counters}
                  \cnt(\mathbf p)=(h,0,N-h).
\end{equation}
The macro $\Read$ is the following finite program. Each $\Move$ or
$\Zero$ uses the regeneration implementation just given.
\begin{enumerate}
\item Make a private copy of a word $Q_{N,x}w$, strip the work suffix
  $w$, and pop $\Zmark$, exposing $\vdash$.
\begin{samepage}
\item In a scan loop, choose between these branches:
  \begin{itemize}
  \item run $\Zero(H)$ and leave the loop;
  \item if the exposed symbol is $\vdash$ or an input letter, run
    $\Move(H,T)$, pop that symbol, and repeat.
  \end{itemize}
  The second branch is unavailable at $\dashv$.
\end{samepage}
\item Remember the exposed input symbol or endmarker in finite control.
  In a restoration loop, choose between $\Zero(T)$ followed by exit
  and $\Move(T,H)$ followed by another iteration. Do not pop any
  tape symbol in this loop.
\item Return from the private call, carrying the remembered symbol and
  the current global values to the caller.
\end{enumerate}
The finite calling context retains the source state and the
remembered symbol throughout nested regenerations. There is no
additional data register for them.

\paragraph*{Example: reading the second input letter.}
Let $x=01$, $N=3$, and $h=2$, with current generation
$([1,2],[\,],[3])$. Choose partition-preserving selections for each
counter instruction, as supplied by Lemma~\ref{lem:counter}.
After stripping the work suffix and $\Zmark$ on its private copy,
the reader proceeds as follows.
\begin{center}
\begin{tabular}{@{}p{.46\linewidth}cc@{}}
\toprule
Step & Exposed symbol & Counters $(H,T,R)$ \\
\midrule
After stripping & $\vdash$ & $(2,0,1)$ \\
$\Move(H,T)$, then pop $\vdash$ & $0$ & $(1,1,1)$ \\
$\Move(H,T)$, then pop $0$ & $1$ & $(0,2,1)$ \\
$\Zero(H)$: leave the scan loop & $1$ & $(0,2,1)$ \\
$\Move(T,H)$ & $1$ & $(1,1,1)$ \\
$\Move(T,H)$ & $1$ & $(2,0,1)$ \\
$\Zero(T)$: leave the restoration loop & $1$ & $(2,0,1)$ \\
\bottomrule
\end{tabular}
\end{center}
The remembered symbol is $1$, the letter at position two. Each nested
regeneration restores the reader's current word, as in
Example~\ref{ex:private-copy}; the outer return then restores the
entire entry native stack. The $H$-pool may now be $[2,1]$ rather
than $[1,2]$. Its size is restored, while the native stack itself is
restored exactly. The lemma below shows that every return with a
partition endpoint has the same returned symbol and counter values.

\begin{lemma}[Reading between partitions]\label{lem:read}
On a lifted source stack, suppose $\Read$ starts with a partition
generation satisfying \eqref{eq:head-counters}. If it returns with a
partition generation, then it returns the symbol at position $h$,
restores its entry native stack, and preserves the counter values.
Such a partition-preserving return always exists.
\end{lemma}
\begin{proof}
Applying Lemma~\ref{lem:conservation} to the partition generations at
entry and return shows that every completed regeneration inside the
read has partition generations at both endpoints.
Lemma~\ref{lem:counter} therefore gives its exact counter effect.
After $j$ scan iterations the counts are
$(h-j,j,N-h)$, and the exposed symbol is at position $j$.
The zero branch can exit only at $j=h$; a further move at that point
has an empty selection pool. Since $h\leq n+1$, the right-endmarker
guard does not prevent these $h$ iterations.
The restoration loop similarly makes exactly $h$ moves from $T$
to $H$ before its zero exit. It restores the counter values, and
Lemma~\ref{lem:private-copy} restores the native stack independently.
For existence, use these iteration counts and the partition-preserving
choices in Lemma~\ref{lem:counter}.
\end{proof}

The proof uses pool sizes to represent the head position and private
copies to preserve the word; these are separate invariants.

\subsection{Ready states and source simulation}

For every source state $q$, give the pool program a designated
\emph{ready state} $\mathsf{ready}(q)$. A \emph{source boundary} is
simply a configuration in a ready state. It has no pending private
call or unfinished simulated transition. The boundary is
\emph{accepting} when $q$ is an accepting state of $A$. These are
conditions on finite control only.

\begin{definition}[Representing a source configuration]
\label{def:simulation-representation}
A pool-machine configuration represents the source configuration
$(q,S,h)$ on $x$, with capacity $N$, if its control is
$\mathsf{ready}(q)$, its native stack is $\iota_{Q_{N,x}}(S)$, its
scratch pools are empty, and its current generation lies in $\Part_N$
and satisfies \eqref{eq:head-counters}.
\defend
\end{definition}

\paragraph*{Example.}
In Example~\ref{ex:source-run}, the source configuration at $q_4$ is
$(q_4,[\bot u,\bot u],1)$ on input $01$.
With capacity three, one representation has control
$\mathsf{ready}(q_4)$, native stack
$[Q_{3,01}u,Q_{3,01}u]$, empty scratch pools, and current generation
$([2],[\,],[1,3])$. Its counter triple $(1,0,2)$ represents head
position one. The names need not occur in numerical order or in any
prescribed pools: the representation requires a partition and the
specified three sizes.

The initialized configuration represents $(q_A^0,S_A^0,0)$.
From $\mathsf{ready}(q)$, simulate one transition as follows.
First call $\Read$. When it returns, choose a transition of $A$ whose
input guard matches the returned symbol and whose translated
top-symbol guard holds on the restored stack.
Perform its native operation $\theta^{\Zmark}$. If this operation
succeeds, implement the head movement.
A right move uses $\Move(R,H)$ and is permitted only if the read
symbol was not $\dashv$. A left move uses $\Move(H,R)$ and is
permitted only if that symbol was not $\vdash$. A stationary move
needs no counter instruction. Enter the next ready state only after
these steps complete. The intermediate phases and their remembered
finite choices are part of the finite control.

\paragraph*{Example: simulating one source transition.}
Continue from the representation of $q_4$ just given. The source
transition to $q_5$ in Example~\ref{ex:source-run} rewrites $u$ as
$v$ and moves the input head right. Its simulation has three stages.
\begin{enumerate}
\item $\Read$ returns the input letter $0$ at position one,
  restoring the native stack $[Q_{3,01}u,Q_{3,01}u]$ and the counter
  triple $(1,0,2)$. Choose its partition-preserving execution.
  Here the only name moved from $H$ to $T$ and back is $2$, so the
  current supports on return are $\{2\}$, $\varnothing$, and
  $\{1,3\}$. Their list order will not matter.
\item The translated source rewrite changes the active word, giving
  native stack $[Q_{3,01}v,Q_{3,01}u]$. The current pools are unchanged.
\item $\Move(R,H)$ first selects name $1$ from old $P_R$ and appends
  it to $P'_H$. Select $2$ from old $P_H$ and append it to $P'_H$,
  then select $3$ from old $P_R$ and append it to $P'_R$.
  After commit the current generation is $([1,2],[\,],[3])$.
\end{enumerate}
Entering $\mathsf{ready}(q_5)$ now gives a representation of
$(q_5,[\bot v,\bot u],2)$. The next source transition pops the
active word. Its native simulation returns to $[Q_{3,01}u]$, while
the counter triple stays $(2,0,1)$: restoring a saved native word
does not restore the earlier input-head position.

Every reachable source boundary has an empty scratch vector and a
native stack of the form $\iota_{Q_{N,x}}(S)$. This structural fact
follows by induction from Lemmas~\ref{lem:prefix-lifting}
and~\ref{lem:private-copy}, independently of name conservation.
By contrast, being ready alone does not assert a partition generation
or a correct head value: a lossy regeneration can reach a ready state.
These semantic properties are established in the next lemma.

A source native pop leaves the current pools unchanged. In particular,
it does not undo an input-head movement made since the corresponding
push. The source head is represented by global counters, whereas the
native stack contains only work data and the common input prefix.

\begin{lemma}[Faithful source simulation]\label{lem:simulation}
Let $N=n+1$. Every finite execution from the initialized ready
configuration to an accepting boundary with current generation in
$\Part_N$ projects to an accepting computation of $A$ on $x$.
Conversely, every finite accepting computation of $A$ on $x$ has a
simulation ending at an accepting boundary with a partition generation.
\end{lemma}
\begin{proof}
For soundness, apply Lemma~\ref{lem:conservation} to the partition
endpoints of the execution. Every completed regeneration in the
execution then has partition generations at both endpoints.
Induct on the completed simulated transitions, using the representation
in Definition~\ref{def:simulation-representation}. Initially it holds
for $(q_A^0,S_A^0,0)$. Lemma~\ref{lem:read} returns the correct symbol
and preserves the head counters, while the private return restores the
exact stack. Lemma~\ref{lem:prefix-lifting} makes the chosen native step
and its guard exact. Lemma~\ref{lem:counter} gives the required head
movement. The endmarker guards keep the head in $\{0,\ldots,n+1\}$,
and the
$T$-pool is again empty. Thus the next ready configuration represents
the indicated successor of $A$. Acceptance at the final boundary is
therefore source acceptance. An unfinished intermediate phase cannot
supply that boundary.

For completeness, follow the chosen accepting computation and use the
converse parts of the read and counter lemmas. A legal left move has
$h>0$; a legal right move has $h\leq n$, hence
$N-h=n+1-h\geq1$. The pool from which the move selects is therefore
nonempty.
The translated native step has the same domain as the source step.
Induction supplies every transition while retaining a partition
generation and the represented source configuration.
\end{proof}

\section{The fixed output protocol and the reduction}
\label{sec:protocol}

We now turn the parameterized simulation into one fixed native pool
machine $M_A$. Take $\Lambda=\Sigma\cup\{\#\}$, with a fresh
separator $\#$; the code letters $a,b$ are disjoint from this
alphabet. Using the codewords defined in Section~\ref{sec:conservation},
put
\[
                  B_N:=\beta(1)\beta(2)\cdots\beta(N).
\]
This is the concatenation of the first $N$ code blocks.
The machine never compares two codewords. The target word in a
membership query specifies the sequence of names that a matching
execution must emit.

\subsection{One fixed program}

The machine has six pools, the name-code register $\kappa$,
and four successive phases. The first two phases initialize the
simulation.
\begin{enumerate}
\item \emph{Names.} Start with the fixed singleton native stack whose
  word is $\bot$, all pools empty, and $\kappa=1$. Repeat at least
  once: emit $\beta(\kappa)$, append $\kappa$ to $P_R$, and push
  one $\Xmark$. After each iteration either leave the phase, or
  advance $\kappa$ and repeat. If the number of iterations is $N$,
  the output is $B_N$, the word is $\bot\Xmark^N$, and the current
  generation is $([\,],[\,],[1,\ldots,N])$.
\item \emph{Input.} Emit $\#$, push $\Dmark$ and $\dashv$, and
  choose a finite word $y\in\Sigma^*$. For each chosen letter, emit
  it and push it. Then push $\vdash\Zmark$ followed by the fixed word
  $u_A$. Put $x=\rev(y)$. The native stack is now
  $\iota_{Q_{N,x}}(S_A^0)$, and the machine enters
  $\mathsf{ready}(q_A^0)$. This phase and both later phases never
  access $\kappa$; its value remains $N$.
\item \emph{Simulation.} Execute Section~\ref{sec:simulation} without
  output. Only an accepting source boundary can enter the audit phase.
\item \emph{Audit.} Emit $\#$. At each iteration, either finish
  immediately or select a name from a current pool and emit its
  codeword. No pool changes during the audit, and finish adds no
  output letter.
\end{enumerate}
The \emph{audit-entry states} are the accepting ready states. For each
such state and exposed native symbol, an instruction emits the audit
separator and enters the audit loop. An \emph{audit entry} is a
configuration in such a state; every reachable audit entry has empty
scratch pools.
A finite iteration count is chosen by a loop with continue and exit
edges, not by storing an unbounded counter in finite control.
All states, alphabets, register slots, instructions, and call sites
depend only on $A$ and $k$. Thus $M_A$, and later its recursion
scheme, are independent of $x$, $n$, and $N$.

Every word in $\Out(M_A)$ has the form
\begin{equation}\label{eq:general-output}
 B_N\#y\#\beta(i_1)\cdots\beta(i_t),
 \qquad N\geq1,\quad y\in\Sigma^*,\quad i_j\in[N],\quad t\geq0.
\end{equation}
The three segments are the name, input, and audit segments.
There is no imposed relation between $N$ and $|y|$ in this general
output language. Not every word of the displayed form is generated:
its silent simulation must reach the audit entry. All partial audits
permitted by such executions are included, even when the preceding
simulation has lost names. The upper bound will treat this entire
language.

\begin{proposition}[The audited reduction]\label{prop:reduction}
For each fixed source automaton $A$, the function
\[
             f(x):=B_{|x|+1}\#\rev(x)\#B_{|x|+1}
\]
is computable by a deterministic logspace transducer and satisfies
\[
 x\in L(A)
 \quad\Longleftrightarrow\quad
 f(x)\in\Out(M_A).
\]
\end{proposition}
\begin{proof}
Write $n=|x|$, $N=n+1$. If $A$ accepts $x$, choose exactly
$N$ name iterations and $y=\rev(x)$ during initialization.
Lemma~\ref{lem:simulation} gives an accepting simulation ending with
a partition generation. The audit can select the names in the order
$1,\ldots,N$, so the complete output is $f(x)$.

Conversely, suppose $M_A$ outputs $f(x)$. The first segment forces
exactly $N$ iterations of the Names phase, since its successive code
blocks determine the iteration count. The second segment forces
$y=\rev(x)$, hence the stored input is exactly $x$. The final
segment emits every initialized name from the current pools. Their
total size is $N$, so their generation at audit entry lies in
$\Part_N$. That entry is an accepting source boundary, and
Lemma~\ref{lem:simulation} yields an accepting computation of $A$
on $x$.

For the reduction complexity, two logarithmic-space counters output
$a^i b$ for $1\leq i\leq n+1$. A read-only two-way scan outputs
$\rev(x)$; the same counter loops output the audit segment. Moreover,
\[
 |B_N|=\sum_{i=1}^N(i+1)=\frac{N(N+3)}2,
 \qquad |f(x)|=N(N+3)+n+2=O(n^2+1).
\]
The reduction outputs only these segments. It never expands an
accepting computation or its native stack.
\end{proof}

\begin{example}[A word that requests a full audit]\label{ex:reduction-word}
For the binary input $x=01$, the reduction uses $N=3$ and
\[
 B_3=\underbrace{ab}_{\beta(1)}\,
     \underbrace{aab}_{\beta(2)}\,
     \underbrace{aaab}_{\beta(3)},
 \qquad f(01)=B_3\#10\#B_3.
\]
The spaces between the displayed codewords are only for readability.
Equality with this requested word has three consequences.
\begin{enumerate}
\item The first segment requires exactly three Names iterations,
  introducing names $1,2,3$.
\item The middle segment requires emitting and pushing $1$ followed
  by $0$. After initialization, scanning the stored input from its
  left end therefore reads $0$ followed by $1$.
\item The final segment requires the audit to select names $1,2,3$
  in that order. Hence all three names must still be available when
  the silent simulation reaches an accepting source boundary.
\end{enumerate}
If the generation $([1],[1],[3])$ from
Example~\ref{ex:move-comparison} were reached at an audit entry, the
audit could emit $\beta(1)\beta(1)\beta(3)$, but could not emit $B_3$.
It would therefore fail to produce $f(01)$. The machine has no special
instruction that checks the last segment; ordinary equality with the
requested membership word imposes the full audit.
\end{example}

\paragraph{The role of the final segment.}
The target $f(x)$ requires a full audit and therefore forces
conservation throughout the simulation. Other generated words may
have partial audits, even after a lossy simulation.
The upper bound in Section~\ref{sec:upper} must account for these words
as well.

\section{Compilation into fixed recursion schemes}
\label{comp:section}\label{sec:compilation}

We implement the native pool machines of
Definition~\ref{def:pool-machine} in the applicative calculus of
Section~\ref{sec:prelim}.  The correspondence concerns the entire
language $\Out(M)$ of outputs of finite executions ending at
\emph{finish}.  It therefore applies to the audited machine even when
an execution loses names or produces a partial audit.
A configuration becomes a ground term: native stacks are represented
by continuations, and current register values are explicit arguments.

Fix a pool machine $M$ of native order $k\geq2$, with $s\geq1$
pool registers and the code register $\kappa$.
Let $\States=\{q_1,\ldots,q_r\}$ be an enumeration of its finite control
set, including all private phases, and let $\Gamma_{\mathrm{nat}}$ be
its native work alphabet.  The permanent physical bottom is $\bot$.
Every primitive native operation leaves all registers unchanged;
pool and code updates are separate instructions.  If a description
combines these actions, finitely many private control states separate
them without changing its finite outputs or native order.
The compiler allows $\kappa$ to be used at any time.
The particular audited machine leaves it unused after initialization,
and Section~\ref{sec:upper} relies on that restriction.

\subsection{Deterministic name codes and committed selection}
\label{comp:selection}\label{sec:codes}

For word output, set
\[
 C:=o\to o,
 \qquad
 \Pool:=(C\to o)\to o.
\]
The following deterministic nonterminals implement the name-code
words $\beta(i)=a^i b$ of Section~\ref{sec:conservation}:
\[
 \begin{aligned}
 \ONE\ z&\longrightarrow a(bz),
 &\ONE&:C,\\
 \NEXT\ c\ z&\longrightarrow a(cz),
 &\NEXT&:C\to C.
 \end{aligned}
\]
Write $c_i:=\NEXT^{i-1}\ONE$, where this notation means
$i-1$ nested applications of $\NEXT$.  For every closed ground term $z$,
the term $c_i z$ deterministically emits $a^i b$ and then continues as $z$.
Thus the name $i$, the codeword $\beta(i)$, and the code term $c_i$ are
distinct objects: $c_i$ implements emission of $\beta(i)$.  Each $c_i$
is closed and contains neither pool operations nor native stack
continuations.

\paragraph*{Example: a code leaves its continuation untouched.}
The first two codes are $c_1=\ONE$ and $c_2=\NEXT\,\ONE$.
Applied to a closed continuation $z:o$, they begin as follows:
\[
 c_1z\longrightarrow_h a(bz),
 \qquad
 c_2z\longrightarrow_h a(c_1z).
\]
In the second expression, the child $c_1z$ emits $ab$ before continuing
as $z$, so the complete prefix emitted by $c_2z$ is $aab$.
For example, $c_2\END$ emits just $aab$, whereas $c_2(c_1\END)$
emits $aab\,ab$.  The argument $z$ specifies what happens after the
codeword; it is not part of the represented name.

Use nonterminals $\Omega:o$, $\EMPTY:\Pool$, and
$\ADD:\Pool\to C\to \Pool$, with rules
\[
 \begin{aligned}
 \Omega&\longrightarrow\Omega,
 &\EMPTY\ \psi&\longrightarrow\Omega,\\
 \ADD\ p\ c\ \psi&\longrightarrow p\,\psi,
 &\ADD\ p\ c\ \psi&\longrightarrow \psi\,c.
 \end{aligned}
\]
A concrete pool $p=[i_1,\ldots,i_\ell]$ has the \emph{canonical pool term}
$\widehat p$, defined by
\[
 \widehat{[\,]}:=\EMPTY,
 \qquad
 \widehat{p\mathbin{\cdot}[i]}:=\ADD\,\widehat p\,c_i.
\]
Here $p\mathbin{\cdot}[i]$ is the list obtained by appending $i$ to $p$.
Only these finite $\ADD$ spines represent pools; an arbitrary closed
term of type $\Pool$ need not do so.  The represented list is finite,
although its length is not bounded by the scheme description.

\begin{lemma}[Committed selection]
\label{comp:selection-lemma}
Let $p$ be a finite pool and $\psi:C\to o$ a closed selection continuation.
Head reduction of $\widehat p\,\psi$ either enters $\Omega$ or reaches
$\psi\,c_i$ for an occurrence of $i$ in $p$; every occurrence is obtainable.
In the latter case, every subsequent use of the argument $c_i$ denotes
the same name.
\end{lemma}

\begin{proof}
Induct on the list length.  The empty pool enters $\Omega$.  At an
$\ADD$ node, the first rule continues the search in the preceding
list and the second invokes $\psi$ with the deterministic code stored in
that node.  Thus selection is completed at the head before the
continuation is invoked.  Repeated uses of its argument duplicate the
closed code $c_i$, whose emitted codeword is fixed; they do not duplicate
an unevaluated selection.
\end{proof}

\paragraph*{Example: selecting once and using the result twice.}
The pool $[1,3]$ is represented by
$\widehat{[1,3]}=\ADD\,(\ADD\,\EMPTY\,c_1)\,c_3$.
Introduce $\mathsf{Twice}:C\to o$ with the rule
\[
 \mathsf{Twice}\ c\longrightarrow c(c\,\END).
\]
If selection chooses name $1$, its first stages are
\[
 \widehat{[1,3]}\,\mathsf{Twice}
 \longrightarrow_h
 \ADD\,\EMPTY\,c_1\,\mathsf{Twice}
 \longrightarrow_h\mathsf{Twice}\,c_1
 \longrightarrow_h c_1(c_1\END).
\]
This emits $\beta(1)\beta(1)=abab$.  Choosing the outer $\ADD$ node
instead reaches $\mathsf{Twice}\,c_3$ and emits
$\beta(3)\beta(3)=aaabaaab$.  These are its only successful outputs;
the search may also enter $\EMPTY$ and fail.

For comparison, let $\mathsf{Choice}:C$ have the two rules
$\mathsf{Choice}\ z\to c_1z$ and $\mathsf{Choice}\ z\to c_3z$.
Then
$\mathsf{Twice}\,\mathsf{Choice}\longrightarrow_h
 \mathsf{Choice}(\mathsf{Choice}\,\END)$ duplicates an
unresolved choice.  Its outer occurrence may choose $c_1$ and its
inner occurrence $c_3$, producing the mixed word $\beta(1)\beta(3)$.
Both $\mathsf{Choice}$ and each $c_i$ are closed, so closedness alone does not prevent
this behavior.  Committed selection passes a deterministic code to
the continuation.  It does not evaluate that code to an output before
passing it, and all these rules still use outside-in semantics.
The same argument applies when the continuation stores its selected
code in two pools: both appended occurrences represent the selected
name, while later selections from either pool remain fresh choices
among that pool's occurrences.

\subsection{Continuation types for all native stack levels}
\label{comp:types}

For a type $\sigma$, the notation $\sigma^r\to\tau$ abbreviates $r$
separate curried arguments of type $\sigma$, followed by result type
$\tau$.  The fixed global interface is
\[
 \mathbf G\to o:=\Pool^{\,s}\to C\to o.
\]
The $s$ pool arguments are followed by the code-register argument.
Here $\mathbf G$ is shorthand for this fixed sequence of argument
types.  These are abbreviations for arrow types, not product types.

We use matching abbreviations for terms.  A \emph{bundle}
$\mathbf u=(u_{q_1},\ldots,u_{q_r})$ is a finite tuple at the level of
mathematical notation, and
\[
 t\mathbf u:=t\,u_{q_1}\cdots u_{q_r}.
\]
Tuples indexed by $\bar q\in\States$ always follow the fixed enumeration
above.  For a global vector $\mathbf g=(p_1,\ldots,p_s,\zeta)$ of terms
$p_i:\Pool$ and $\zeta:C$, similarly
$t\mathbf g:=t p_1\cdots p_s\zeta$.  Concatenated bundles mean successive
applications of this form.  Neither the type abbreviations nor the
term abbreviations add a product type or tuple constructor to the
calculus.

\paragraph*{Example: expanding a bundle.}
Suppose $r=s=2$ and $u_{q_1},u_{q_2}:\sigma$.
The type and term abbreviations expand as
\[
 \begin{aligned}
 \sigma^2\to\mathbf G\to o
 &=\sigma\to\sigma\to\Pool\to\Pool\to C\to o,\\
 t\mathbf u\mathbf g
 &=t\,u_{q_1}\,u_{q_2}\,p_1\,p_2\,\zeta.
 \end{aligned}
\]
Thus $t$ takes five separate arguments, rather than two tuple-valued
arguments.  The fixed state enumeration determines the order of the
first two arguments.

At each native level $2\leq j\leq k$, the \emph{passive list} consists
of the components after the active top component and may be empty.
Define the types $\Cont{k},\Cont{k-1},\ldots,\Cont{1}$ in descending order by
\begin{equation}
\label{comp:bundle-types}
 \Cont{j}:=\Cont{j+1}^{\,r}\to\cdots\to \Cont{k}^{\,r}
       \to\mathbf G\to o
 \qquad(1\leq j\leq k).
\end{equation}
When $j=k$, the first sequence of arguments is empty, so
$\Cont{k}=\mathbf G\to o$.  A \emph{stack continuation} of type
$\Cont{j}$ represents an order-$j$ native stack for one possible resume
state.  It awaits the passive lists at higher levels and the globals
to be used when it is invoked.  A bundle contains one such continuation
for each state in $\States$.  The representations below use this same
interface both for an entire active stack and for a saved suffix,
which may be empty.  The argument position will specify which object
is represented.

For every $q\in\States$ and exposed native symbol
$\gamma\in\Gamma_{\mathrm{nat}}\cup\{\bot\}$, introduce a configuration
nonterminal
\[
 F_{q,\gamma}:\Cont{1}^{\,r}\to \Cont{2}^{\,r}\to\cdots\to \Cont{k}^{\,r}
             \to\mathbf G\to o.
\]
A term headed by $F_{q,\gamma}$ represents a configuration with control $q$
and exposed symbol $\gamma$.  Its first bundle describes the word below
$\gamma$.  At level $j\geq2$, bundle $j$ describes the passive list of
order-$(j-1)$ stacks.  Crucially, none of these bundles contains a
captured value of a global register.
There is one component for every possible control state at which a
saved stack may later be resumed; the bundle does not save the control
state at the time of the push.

\paragraph*{Example: two native levels.}
For $k=2$, the continuation types and their orders are
\[
 \begin{aligned}
 \Cont{2}&=\mathbf G\to o,
 &\ord(\Cont{2})&=4,\\
 \Cont{1}&=\Cont{2}^{\,r}\to\mathbf G\to o,
 &\ord(\Cont{1})&=5.
 \end{aligned}
\]
Indeed, $C$ has order one and $\Pool$ has order three, so a function
taking the pool arguments has order four.  Taking a $\Cont{2}$ argument
raises the next order to five.  Finally, $F_{q,\gamma}$ takes
$\Cont{1}$ arguments and therefore has order six.
The numbers $r$ and $s$ determine how many arguments are present;
repeating arguments of the same type does not raise the order further.
The general order calculation appears in the proof of
Proposition~\ref{prop:compilation}.

\subsection{A precise representation of native stacks}
\label{comp:representation}

We write words bottom first and higher stacks as top-first nonempty
lists.  In the definitions below we also allow empty words and empty
list suffixes, solely to represent the predecessor of the permanent
bottom and the end of a passive list.

For every $j\in\{1,\ldots,k\}$ and $q\in \States$, choose a nonterminal
$D_{j,q}:\Cont{j}$ that, when supplied with all its arguments, rewrites to
$\Omega$.  These are finitely many dummy continuations.  Define an
$r$-tuple $\boldsymbol{\mathcal R}_j(S)$, with components of type $\Cont{j}$,
by
\begin{equation}
\label{comp:representation-equations}
\begin{aligned}
 \mathcal R_{1,q}(\eps)&:=D_{1,q},\\
 \mathcal R_{1,q}(w\gamma)&:=F_{q,\gamma}\,
                       \boldsymbol{\mathcal R}_1(w),\\
 \mathcal R_{j,q}([\,])&:=D_{j,q} &&(2\leq j\leq k),\\
 \mathcal R_{j,q}(S::\mathcal L)&:=
       \mathcal R_{j-1,q}(S)\,
       \boldsymbol{\mathcal R}_j(\mathcal L)
       &&(2\leq j\leq k).
\end{aligned}
\end{equation}
In the last equation $S$ is the active order-$(j-1)$ stack and $\mathcal L$ is
the list of remaining order-$(j-1)$ components.  The first $r$ arguments
of $\Cont{j-1}$ each have type
$\Cont{j}$, so applying the $r$ components of
$\boldsymbol{\mathcal R}_j(\mathcal L)$ leaves a term of type $\Cont{j}$.
All equations are therefore well typed.  These are mathematical
definitions of finite representing terms, by induction on the stack
structure.  They introduce no nonterminal or rule indexed by an
unbounded stack.

The representation is \emph{structurally independent of the globals}:
$\mathcal R_{j,q}(S)$ is built only from configuration nonterminals,
applications, and fixed dummies.  It depends on $S$ and the prospective
resume state $q$, and contains neither a pool value nor a code-register
value.  Its type instead leaves the current globals to be supplied
when the continuation is invoked.  This is stronger than merely saying
that the representing term is closed.

If $S_k$ is a native order-$k$ stack and
the concrete pools and code register are $r_1,\ldots,r_s$ and $\kappa$,
put
\[
 \mathbf g=(\widehat r_1,\ldots,\widehat r_s,c_\kappa).
\]
These are closed terms of the prescribed global types.  The represented
configuration in control state $q$ is
\begin{equation}
\label{comp:represented-configuration}
 \mathcal R_{k,q}(S_k)\,\mathbf g:o.
\end{equation}
Decompose the active path of $S_k$ as
\[
 S_1=w\gamma,
 \qquad
 S_j=S_{j-1}::\mathcal L_j\quad(2\leq j\leq k).
\]
Then \eqref{comp:represented-configuration} is exactly
\[
 F_{q,\gamma}\,\mathbf u_1\cdots\mathbf u_k\,\mathbf g,
 \qquad
 \mathbf u_1=\boldsymbol{\mathcal R}_1(w),
 \quad
 \mathbf u_j=\boldsymbol{\mathcal R}_j(\mathcal L_j)\quad(j\geq2).
\]
Thus the passive bundles have precisely the form just defined,
independent of the globals.

\subsection{Rules for the primitive instructions}
\label{comp:rules}

In the rule schemata of this subsection, we use
\[
 \mathbf u_j=(u_{j,\bar q})_{\bar q\in\States},\quad u_{j,\bar q}:\Cont{j},
 \qquad
 \mathbf g=(p_1,\ldots,p_s,\zeta),\quad p_i:\Pool,\quad\zeta:C
\]
as bundles of pairwise distinct \emph{formal parameters}.  Their
concrete substitutions are the representing terms from the preceding
subsection.  Thus
$F_{q,\gamma}\mathbf u_1\cdots\mathbf u_k\mathbf g$ expands to a legal
rule left-hand side in Definition~\ref{def:schemes}.
The displayed rule schemata reuse parameter names.
Each rule has its own local parameters.
For $1\leq j\leq k$ and $\bar q\in\States$, abbreviate
\begin{equation}
\label{comp:current-prefixes}
 v_{j,\bar q}:=F_{\bar q,\gamma}\mathbf u_1\cdots\mathbf u_j:\Cont{j},
 \qquad
 \mathbf v_j:=(v_{j,\bar q})_{\bar q\in\States}.
\end{equation}
After a concrete substitution,
\eqref{comp:representation-equations} identifies $v_{j,\bar q}$ with
the continuation for the entire active order-$j$ stack $S_j$.

\begin{samepage}
The two bundle notations therefore have the following roles:
\begin{center}
\begin{tabular}{@{}ll@{}}
\toprule
Bundle & Object represented\\
\midrule
$\mathbf u_1$ & Word below the exposed symbol\\
$\mathbf u_j$, $j\geq2$ & Passive list after the active component\\
$\mathbf v_j$ & Entire active order-$j$ stack\\
\bottomrule
\end{tabular}
\end{center}
\end{samepage}
The first two objects may be empty.  A push makes the old active
object part of a new predecessor or passive list, which explains why
the push rules below replace one $\mathbf u_j$ by $\mathbf v_j$.

\paragraph{Native operations.}
An identity operation with next state $q'$ has right-hand side
\[
 F_{q',\gamma}\mathbf u_1\cdots\mathbf u_k\mathbf g.
\]
A top rewrite from $\gamma$ to $e$, with
$\gamma,e\in\Gamma_{\mathrm{nat}}$, uses the same expression with $F_{q',e}$.
The native push rules are
\[
\begin{aligned}
 \push{1}(e):\quad&
 F_{q',e}\mathbf v_1\mathbf u_2\cdots\mathbf u_k\mathbf g,\\
 \push{i}\ (2\leq i\leq k):\quad&
 F_{q',\gamma}\mathbf u_1\cdots\mathbf u_{i-1}
       \mathbf v_i\mathbf u_{i+1}\cdots\mathbf u_k\mathbf g.
\end{aligned}
\]
For every $1\leq i\leq k$, the pop rule is
\[
 \pop{i}:\quad
 u_{i,q'}\mathbf u_{i+1}\cdots\mathbf u_k\mathbf g.
\]
When $i=k$, the displayed sequence of higher bundles is empty.
Top-symbol guards are built into the index $\gamma$.  Include a rule
for each instruction whose control state and top-symbol guard match,
except that no level-one pop or rewrite rule is included at the
physical bottom.
Guard matching does not decide whether a higher pop is defined:
on a singleton active list, that rule invokes a dummy and enters
$\Omega$.  Only the branch that chooses this undefined operation fails;
other instruction rules at the same configuration remain available.
If no rule matches a control-symbol pair, give it a rule to $\Omega$.
Loops use cycles in the finite control graph.  Repeating a loop does
not require additional nonterminals or rules.

\begin{example}[Restoring a word with the current globals]
\label{comp:order-two-example}
Take $k=2$ and work symbols $u,v,w$.
The stack $[\bot uv]$, in state $q$ with global vector $\mathbf g_0$,
is represented by
\[
 F_{q,v}\mathbf u_1\mathbf u_2\mathbf g_0,
 \qquad
 \mathbf u_1=\boldsymbol{\mathcal R}_1(\bot u),
 \quad
 \mathbf u_2=\boldsymbol{\mathcal R}_2([\,]).
\]
Here $\mathbf u_1$ remembers the word below the exposed $v$, and
$\mathbf u_2$ is the empty passive list.  A second-level push makes
the whole old stack the new passive list.  Its saved bundle is
$\mathbf v_2$, whose component for any possible resume state $\bar q$ is
\[
 v_{2,\bar q}=F_{\bar q,v}\mathbf u_1\mathbf u_2
             =\mathcal R_{2,\bar q}([\bot uv]).
\]
No global argument has yet been supplied to this saved term.
Throughout this example, $\mathbf u_1,\mathbf u_2,\mathbf v_2$ denote
these fixed entry bundles.

Now modify the active word and update the globals, while keeping the
saved word below it:
\begin{center}
\begin{tabular}{@{}lll@{}}
\toprule
Operation & Native stack & Globals\\
\midrule
Initial configuration & $[\bot uv]$ & $\mathbf g_0$\\
$\push{2}$ & $[\bot uv,\bot uv]$ & $\mathbf g_0$\\
$\pop{1};\push{1}(w)$ & $[\bot uw,\bot uv]$ & $\mathbf g_0$\\
Register updates & $[\bot uw,\bot uv]$ & $\mathbf g_1$\\
$\pop{2}$, resuming in $q'$ & $[\bot uv]$ & $\mathbf g_1$\\
\bottomrule
\end{tabular}
\end{center}
The final pop invokes the $q'$ component of the saved bundle with the
current globals:
\[
 v_{2,q'}\mathbf g_1
 =F_{q',v}\mathbf u_1\mathbf u_2\mathbf g_1.
\]
The word is restored, the updated globals survive,
and the resumed control is $q'$, which need not equal the entry state
$q$.  Had $\mathbf g_0$ been included in the saved term, this pop would
incorrectly undo the intervening register updates.
\end{example}

\paragraph{Register updates.}
Write $\mathbf g[p_j\leftarrow t]$ for the vector obtained by replacing
its $j$th pool component by the term $t:\Pool$, and
$\mathbf g[\zeta\leftarrow c]$ for replacement of its code component
by $c:C$.  All other components are unchanged.  These are expressions
in the existing formal parameters, not new variables.
Each instruction in the following table has right-hand side
$F_{q',\gamma}\mathbf u_1\cdots\mathbf u_k$ applied to the displayed
global vector.
\begin{center}
\begin{tabular}{@{}ll@{}}
\toprule
Instruction & Global vector supplied to the successor\\
\midrule
Clear pool $j$ & $\mathbf g[p_j\leftarrow\EMPTY]$\\
Copy pool $i$ to pool $j$ & $\mathbf g[p_j\leftarrow p_i]$\\
Reset $\kappa$ to $1$ & $\mathbf g[\zeta\leftarrow\ONE]$\\
Advance $\kappa$ & $\mathbf g[\zeta\leftarrow\NEXT\,\zeta]$\\
Append current name to pool $j$ &
  $\mathbf g[p_j\leftarrow\ADD\,p_j\,\zeta]$\\
\bottomrule
\end{tabular}
\end{center}

\paragraph{Selection.}
For a selection-and-append instruction from pool slot $i$ to pool
slot $j$, introduce an auxiliary nonterminal, specific to that
instruction and exposed native symbol $\gamma$,
\[
 K:\Cont{1}^{\,r}\to\cdots\to \Cont{k}^{\,r}
       \to\mathbf G\to C\to o.
\]
The second rule below also binds a fresh parameter $c:C$.
Use the two-stage implementation
\[
\begin{aligned}
 F_{q,\gamma}\mathbf u_1\cdots\mathbf u_k\mathbf g
  &\longrightarrow
  p_i\bigl(K\mathbf u_1\cdots\mathbf u_k\mathbf g\bigr),\\
 K\mathbf u_1\cdots\mathbf u_k\mathbf g\,c
  &\longrightarrow
  F_{q',\gamma}\mathbf u_1\cdots\mathbf u_k
       \mathbf g[p_j\leftarrow\ADD\,p_j\,c].
\end{aligned}
\]
For selection-and-emission,
replace the second right-hand side by
\[
 c\bigl(F_{q',\gamma}\mathbf u_1\cdots\mathbf u_k\mathbf g\bigr).
\]
By Lemma~\ref{comp:selection-lemma}, $K$ receives a deterministic code
for one selected occurrence.  The partially applied $K$ temporarily
contains the globals, but is used only as a selection continuation:
it is never installed in a native bundle.

\paragraph{Output and termination.}
To emit the current code, use
\[
 \zeta\bigl(F_{q',\gamma}\mathbf u_1\cdots\mathbf u_k\mathbf g\bigr).
\]
To emit a literal $\sigma\in\Lambda$, replace $\zeta$ in this expression
by the unary terminal $\sigma$.  The finish instruction has right-hand
side $\END$; this end marker is not a letter of the emitted word.
In every rule schema of this subsection, each $\mathbf v_i$ is an
abbreviation for the partial applications in
\eqref{comp:current-prefixes}.  Expanding these abbreviations gives
rules in the original applicative calculus, with no lambda abstraction
or tuple constructor.

\paragraph{The use of unsafety.}
In the selection-and-append rule, the stored term
$\ADD\,p_j\,c:\Pool$ has order three and contains the selected-code
parameter $c:C$ of order one. It is passed as a global argument to the
next configuration nonterminal. This is an argument occurrence of a
higher-order term containing a lower-order parameter, the dependency
forbidden by the safety condition recalled in the preliminaries.
Simple typing permits this rule. Committed selection supplies the
parameter $c$ with a deterministic code for the selected name.
Copies of that code therefore denote the same name. The rule still
contains the dependency forbidden by safety.

\begin{example}[The third native level]
\label{comp:order-three-example}
Example~\ref{comp:order-two-example} shows how one saved word is
restored.  At the third native level, the same mechanism saves and
restores an entire order-two list.  For $k=3$, the continuation types are
\[
 \Cont{3}=\mathbf G\to o,
 \qquad
 \Cont{2}=\Cont{3}^{\,r}\to\mathbf G\to o,
 \qquad
 \Cont{1}=\Cont{2}^{\,r}\to\Cont{3}^{\,r}\to\mathbf G\to o.
\]
For word pools, these types have orders $4,5,6$, respectively, so
the configuration nonterminals have order seven.

\begin{samepage}
At $F_{q,\gamma}\mathbf u_1\mathbf u_2\mathbf u_3\mathbf g$, use
$\mathbf v_j$ from \eqref{comp:current-prefixes}.  The six native
push and pop operations become
\begin{center}
\begin{tabular}{@{}ll@{}}
\toprule
Operation & Right-hand side\\
\midrule
$\push{1}(e)$ &
$F_{q',e}\mathbf v_1\mathbf u_2\mathbf u_3\mathbf g$\\
$\pop{1}$ &
$u_{1,q'}\mathbf u_2\mathbf u_3\mathbf g$\\
$\push{2}$ &
$F_{q',\gamma}\mathbf u_1\mathbf v_2\mathbf u_3\mathbf g$\\
$\pop{2}$ &
$u_{2,q'}\mathbf u_3\mathbf g$\\
$\push{3}$ &
$F_{q',\gamma}\mathbf u_1\mathbf u_2\mathbf v_3\mathbf g$\\
$\pop{3}$ &
$u_{3,q'}\mathbf g$\\
\bottomrule
\end{tabular}
\end{center}
\end{samepage}
The new passive bundle $\mathbf v_3$ for a third-level push represents
the current order-three stack as the new passive list.  It still awaits
the globals.  Thus a later third-level pop exposes the saved
order-two stack and receives the current global values, even if many
regenerations have occurred in between.
\end{example}

\subsection{Operational correspondence and the order bound}
\label{comp:correspondence}

\begin{lemma}[Native operations and global persistence]
\label{comp:native-lemma}
Let a native instruction from $q$ to $q'$ have storage operation
$\theta$, and suppose its guard matches the top symbol of $S$.
If $\theta(S)$ is defined, its rule gives
\[
 \mathcal R_{k,q}(S)\,\mathbf g
 \longrightarrow_h
 \mathcal R_{k,q'}(\theta(S))\,\mathbf g.
\]
If a higher pop is undefined, the branch choosing its rule has no
finite successful output.
\end{lemma}

\begin{proof}
The word-push and top-rewrite cases follow from the second equation of
\eqref{comp:representation-equations}.  For a word pop, $u_{1,q'}$ is
the continuation for the word below the exposed symbol. Applying it
to the unchanged passive bundles at levels $2,\ldots,k$ and to the
globals gives the required successor. An identity operation changes
only the control component.

Fix $i\geq2$ and write the active order-$i$ stack as
$S_i=S_{i-1}::\mathcal L_i$.  By repeated use of
\eqref{comp:representation-equations},
\[
 v_{i,\bar q}
 =\mathcal R_{i-1,\bar q}(S_{i-1})
      \boldsymbol{\mathcal R}_i(\mathcal L_i)
 =\mathcal R_{i,\bar q}(S_i).
\]
After $\push{i}$, the active order-$(i-1)$ stack is still
$S_{i-1}$, while its passive list is $S_i$.  Thus replacing bundle $i$
by $\mathbf v_i$ gives precisely the new representation.  If
$\mathcal L_i=S'::\mathcal L_i'$, then
\[
 u_{i,q'}
 =\mathcal R_{i-1,q'}(S')
       \boldsymbol{\mathcal R}_i(\mathcal L_i').
\]
Applying it to the higher-level passive bundles
$\mathbf u_{i+1},\ldots,\mathbf u_k$ and to $\mathbf g$ therefore
represents the stack after $\pop{i}$.  If $\mathcal L_i$ is empty, the
selected component is $D_{i,q'}$ and enters $\Omega$ instead.
For $i=k$, there are no higher-level passive bundles to supply.

All resulting stack terms are the representations already defined in
\eqref{comp:representation-equations}, so their structural independence
of the globals is preserved.  Register instructions leave these terms
untouched.  Consequently a later pop receives the current explicit
globals, regardless of the values present when the stack was saved.
\end{proof}

\begin{proposition}[Compilation of a native pool machine]
\label{prop:compilation}
For every fixed native order-$k$ pool machine $M$ of
Definition~\ref{def:pool-machine}, with $k\geq2$, there is a fixed
nondeterministic outside-in word recursion scheme $G_{M}^{\mathrm w}$
of order at most $k+4$ such that
\[
 L(G_{M}^{\mathrm w})=\Out(M).
\]
\end{proposition}

\begin{proof}
Use the rules above and a ground start rule representing the machine's
fixed initial control and stack, with $\EMPTY$ in every pool slot and
$\ONE$ in the code slot.  Resetting and advancing the code register
preserve its interpretation as $c_\kappa$.  Appending its value, copying,
and clearing preserve canonical pool terms.  By
Lemma~\ref{comp:selection-lemma}, every permitted selection is realizable
in finitely many head steps, and any selection that invokes its
continuation has chosen an actual pool occurrence.  Appending the
selected code again gives a canonical pool term.
Native operations are correct by Lemma~\ref{comp:native-lemma}.
Literal and name emissions have the stated continuation.  Thus
every finite successful machine execution gives a finite successful
outside-in derivation with the same output.

Conversely, consider a finite successful outside-in derivation from a
reachable represented configuration, with canonical pool terms and
code term $c_\kappa$.  Its configuration head chooses an instruction
rule.  A native operation with a defined result produces its represented
successor configuration.  A register update preserves the canonical
representations of the global values.  For a selection instruction,
reduction follows a finite chain of pool nodes.  It either invokes $K$
with the code of an occurrence in the pool or reaches $\Omega$.
A code term can only emit its
fixed codeword before continuing with the supplied argument.
A successful derivation therefore cannot enter $\Omega$ through
either a selection branch or a dummy continuation. Reading its successive
configuration heads recovers a
finite machine execution ending at finish, with the same word.
This proves equality of the finite-output languages.  It does not
assert a strong bisimulation: even a nonempty pool has the additional
unsuccessful branch
\[
 \ADD\,\EMPTY\,c_1\,\psi
 \longrightarrow_h\EMPTY\,\psi
 \longrightarrow_h\Omega.
\]
That branch contributes no finite output.

It remains to check all type orders.  Let
$d:=\ord(\Pool)$; here $d=3$, and
$\ord(C)<d$.  From \eqref{comp:bundle-types}, descending
induction gives
\[
 \ord(\Cont{j})=d+k-j+1.
\]
Indeed $\Cont{k}=\mathbf G\to o$ has order $d+1$, since there is at
least one pool register.  For $j<k$, its first $r$ arguments have type
$\Cont{j+1}$, of larger order than every subsequent argument type.
Consequently each $F_{q,\gamma}$ has order $d+k+1=k+4$.
Each selection auxiliary $K$ has the same order, because its extra
argument has type $C$ and $\ord(C)<d$.
The dummy continuations have order at most $d+k$, and $\ADD$ has
order $d+1$.  In the word construction, $\NEXT$ has order two.
Every other nonterminal has order below $d+k+1$.  Thus no auxiliary
nonterminal exceeds the order $d+k+1$ of the configuration nonterminals.
For fixed native order $k$, the orders of the continuation and
configuration types depend on the code and pool types only through
$d$.  The same calculation therefore applies to the tree
interpretation below, where $d=2$.
All bundles expand to finite lists of explicit partial applications,
so no implicit function constructor is used.

This agrees with the order-six calculation for $k=2$ in
Section~\ref{comp:types}.  The order-six and order-seven constructions
use the same rules with two and three native stack levels, respectively.

The control-state set, native alphabet, register list, and $k$ are fixed.
Hence all nonterminals and rules form a fixed finite scheme.  The
number of names, native-stack lengths, and number of regenerations
affect only derived terms, not the scheme description.
\end{proof}

\subsection{Tree output saves one type order}
\label{comp:tree}

First define precisely how a word output is displayed as a tree.
Every word in
\[
 \bigl(\Lambda\cup\{a^i b:i\geq1\}\bigr)^*
\]
has a unique factorization into literal letters and name-code blocks,
since $\Lambda$ is disjoint from $\{a,b\}$.
Take a ranked alphabet in which $\sigma\in\Lambda$ and $a$ are unary,
$b$ and a fresh $\END$ are nullary, and a fresh $\br$ is binary.
For $i\geq1$, write $a^i(b)$ for a chain of $i$ unary $a$-nodes above
the leaf $b$.
Define the \emph{comb encoding} on these words by
\begin{equation}\label{eq:comb}
\begin{aligned}
 \comb(\eps)&:=\END,\\
 \comb(\sigma w)&:=\sigma\bigl(\comb(w)\bigr)
       &&(\sigma\in\Lambda),\\
 \comb(a^i b w)&:=\br\bigl(a^i(b),\comb(w)\bigr)
       &&(i\geq1).
\end{aligned}
\end{equation}
\paragraph*{Example: building a comb from its blocks.}
Consider the word $ab\,\sigma\,a^2b$.
The first code block creates a branching node with left child $a(b)$.
Its right child begins with the unary literal $\sigma$.
The final code block creates another branching node, with left child
$a^2(b)$ and right child $\END$.
Thus
\[
 \comb(ab\,\sigma\,a^2b)
 =\br\bigl(a(b),\sigma(\br(a^2(b),\END))\bigr).
\]
Reading the right spine recovers these same three blocks, in order.
The map is injective: its right spine determines the sequence of
literal letters and code blocks, and each left child of a $\br$ node
determines its code index.  Its image can be recognized, and the unique
word recovered, in linear time in a tree's preorder length.

For tree compilation set $C:=o$, and replace the code rules by
\[
 \ONE\longrightarrow a\,b,
 \qquad
 \NEXT\ c\longrightarrow a\,c.
\]
Thus $c_i:=\NEXT^{i-1}\ONE$ is now a closed ground term whose unique
output is $a^i(b)$.  Keep $\Pool=(C\to o)\to o$ and the same
$\EMPTY$ and $\ADD$ rules.  Replace each name-emission term $c\,z$ by
$\br\,c\,z$, including emission of the current code.  Literal emissions
remain unary and finish produces $\END$.
These are the only changes to the compiler.

\begin{center}
\begin{tabular}{@{}lll@{}}
\toprule
 & Word interpretation & Tree interpretation\\
\midrule
Code type $C$ & $o\to o$ & $o$\\
Name emission before $z$ & $c\,z$ & $\br\,c\,z$\\
Pool order $d$ & $3$ & $2$\\
Order of $F_{q,\gamma}$ and $K$ & $k+4$ & $k+3$\\
\bottomrule
\end{tabular}
\end{center}
For example, when $k=2$ the configuration order decreases from six to
five.  When $k=3$, the continuation orders $4,5,6$ in
Example~\ref{comp:order-three-example} become $3,4,5$, and the
configuration order decreases from seven to six.

\begin{proposition}[Tree compilation]
\label{prop:tree-compilation}
For every fixed native order-$k$ pool machine $M$ of
Definition~\ref{def:pool-machine}, with $k\geq2$, there is a fixed
nondeterministic outside-in tree recursion scheme $G_{M}^{\mathrm t}$
of order at most $k+3$ such that
\[
 L_{\mathrm{tree}}(G_{M}^{\mathrm t})
 =\{\comb(w):w\in\Out(M)\}.
\]
\end{proposition}

\begin{proof}
Committed selection still precedes emission at the head.  In every
emitted $\br\,c_i\,z$, the left argument is a closed deterministic code
with no pool or native continuation inside it, and the right argument
is the sole continuation of the machine.  Hence a finite successful
derivation follows one finite machine execution along this right
spine, and its tree is exactly the comb of the emitted word.
Conversely every finite successful execution produces that tree.
All native and register-update rules, and the proof of canonical pool
representation, are unchanged.

Now $\ord(C)=0$ and $d=\ord(\Pool)=2$.
The common calculation in Proposition~\ref{prop:compilation} gives
$\ord(\Cont{j})=d+k-j+1$ and configuration and selection
order $d+k+1=k+3$.  The remaining nonterminals have no larger order.
The machine and all rule schemata are fixed and finite.
\end{proof}

The preorder word $\pre(\comb(w))$ is obtained by inserting $\br$
before each code block of $w$ and appending $\END$ at the end.
It has linear size in $|w|+1$ and can be produced by a logspace
transducer.  This encoding specifies the entire finite ranked tree.

\section{An upper bound for the entire output language}
\label{sec:upper}

The reduction uses only words with full audits.  To prove an upper
bound for $\Out(M_A)$, we must also decide membership for words whose
audit segment omits some initialized names.  An execution producing
such a word may lose names, so its simulation of the input head need
not be faithful.  We therefore analyze the actual pool machine $M_A$,
including its lossy executions.
First, replacing each pool list by its support preserves all
transition possibilities.  We then use symmetry of the initial
supports to reduce the audit condition to the number of names
available at a reachable audit entry.

\subsection{Parsing an arbitrary output}

Given a candidate word $w$, first check whether it has the form
\eqref{eq:general-output}.  The name-code alphabet, input alphabet, and
separator are disjoint.  The first segment must contain the successive
blocks $ab,a^2b,\ldots,a^Nb$ for some $N\geq1$, and every audit block must
have its index in $[N]$.  Reject any malformed word, in particular an
audit requesting a name outside this universe.  These checks take
polynomial time in $|w|$.
Let $y$ be the middle segment, put $x=\rev(y)$, and let
\[
 E:=\{i_1,\ldots,i_t\}\subseteq[N]
\]
be the set of distinct names requested by the audit.  The order and
repetitions in the audit sequence impose no further condition: the audit
selects
nondestructively and changes no pool, so it can emit the specified
suffix exactly when all names of $E$ are available at audit entry.

\begin{example}[Parsing a partial audit]\label{ex:partial-audit}
For a binary input alphabet, consider the candidate
\[
 B_3\#10\#\beta(1)\beta(1)\beta(3).
\]
The first segment is $ab\,a^2b\,a^3b$, so the initialized universe is
$[3]$.  The middle segment is $y=10$, and hence the stored source
input is $x=01$.  The audit requests name $1$ twice and name $3$ once,
so $E=\{1,3\}$ has size two.  Since selecting a name does not remove
it, two occurrences of $\beta(1)$ impose the same availability
condition as one.  Replacing the last block by $\beta(4)$ would be
rejected at the parsing stage because $4\notin[3]$.

Passing these checks does not establish membership.  The remaining
question is whether the actual pool machine can reach an audit entry
with names $1$ and $3$ available.  Such an execution may lose names
and need not faithfully simulate $A$ on $x$.
\end{example}

Example~\ref{ex:lossy-audit} shows why a partial audit cannot be
decided by testing membership in the source language alone.

\begin{example}[A partial audit after an incorrect read]
\label{ex:lossy-audit}
For this example, choose a simple source automaton $A_0$ of native
order two, with input alphabet $\{0,1\}$, initial stack $[\bot]$,
initial state $s_0$, and sole accepting state $s_{\rm acc}$.
Its only transitions are the two rows below.  Both have native
top-symbol guard $\bot$ and leave the native stack unchanged.
\begin{center}
\begin{tabular}{@{}llrl@{}}
\toprule
State & Input guard & Head move & Next state\\
\midrule
$s_0$ & $\vdash$ & $+1$ & $s_1$\\
$s_1$ & $\vdash$ & $0$ & $s_{\rm acc}$\\
\bottomrule
\end{tabular}
\end{center}
After the first transition, the head is at position one.  That
position contains the first input letter, or the right endmarker
when the input is empty.  It never contains $\vdash$, so the second
transition is unavailable on every input.  Thus $L(A_0)=\varnothing$.

Nevertheless, the pool machine $M_{A_0}$ can generate the candidate
of Example~\ref{ex:partial-audit}.  Initialize with $N=3$ and $x=01$,
which emits $B_3\#10$ and gives native stack $[Q_{3,01}]$ and
current generation $([\,],[\,],[1,2,3])$.  The following execution
reaches an audit entry.
\begin{enumerate}
\item At $\mathsf{ready}(s_0)$, run $\Read$ with partition endpoints.
  It returns $\vdash$ and restores the counter values $(0,0,3)$.
  For the right move, $\Move(R,H)$ selects name $2$ first from
  $P_R$ and appends it to $P'_H$, then selects $1$ and $3$ from
  $P_R$ and appends them to $P'_R$.  After commit, the current
  generation is
  \[
    ([2],[\,],[1,3]).
  \]
  The machine enters $\mathsf{ready}(s_1)$, correctly representing
  head position one.
\item The next $\Read$ exposes $\vdash$ on its private word copy.
  Choose the scan loop's $\Zero(H)$ branch immediately, without
  scanning to position one.  This regeneration may select
  $1,1,3$ from $P_R$ and append all three occurrences to $P'_R$.
  It completes its three selections and commits
  \[
    ([\,],[\,],[1,1,3]).
  \]
  Name $2$ has been lost.  The zero instruction has returned even
  though its entry $H$-pool was nonempty.
\item The reader remembers $\vdash$.  Its restoration loop can
  take $\Zero(T)$, again selecting $1,1,3$ from $P_R$.  This leaves
  the displayed generation unchanged.  The outer private return
  restores the native stack $[Q_{3,01}]$ exactly, as guaranteed by
  Lemma~\ref{lem:private-copy}, but the returned symbol is incorrect:
  the source head at position one should read $0$.
\item The returned $\vdash$ enables the simulated transition from
  $s_1$ to $s_{\rm acc}$.  Its translated native guard holds at
  $\Zmark$, and its stationary head move needs no regeneration.
  The resulting audit entry has names $1$ and $3$ available.
  The audit emits $\#$ and selects $1,1,3$, giving
  \[
    B_3\#10\#\beta(1)\beta(1)\beta(3)\in\Out(M_{A_0}).
  \]
\end{enumerate}
The scratch pools are empty after each commit, and every private
return restores its entry native stack.  The failure is the loss
of name $2$, which permits the incorrect zero exit and input read.
A full audit would exclude this execution because name $2$ can never
be recovered.  The partition-endpoint hypothesis in
Lemma~\ref{lem:simulation} is what rules out this behavior in the
hardness reduction.
\end{example}

Return to the fixed machine $M_A$, and fix the parsed values $N$ and
$x$ for the remainder of the construction.
The \emph{silent phase} is the Simulation phase, from the end of the
Input phase to an audit entry. Its initial native stack is
$\iota_{Q_{N,x}}(S_A^0)$, where $S_A^0$ is the fixed initial stack of
$A$.  Its higher levels are singleton lists and its word is
$Q_{N,x}u_A$, with the fixed initial source suffix $u_A$.
The reserve pool is the ordered list $[1,\ldots,N]$, all other pools
are empty, and the code register has value $N$ and is unused in this
phase.  No relation between $N$ and $|x|$ is assumed.  In particular,
this decision procedure also handles outputs that do not have the
form used in the hardness reduction.

\subsection{Pool supports and renaming of names}

Let
\[
 I:=\{H,T,R,H',T',R'\}
\]
be the six pool labels.  A concrete pool vector is
$\mathbf r=(r_i)_{i\in I}$, where every $r_i$ is a finite list over the
\emph{fixed} universe $[N]$.  Its support vector is
\[
 \mathbf U(\mathbf r):=(\supp(r_i))_{i\in I}.
\]
\paragraph*{Example: what a support forgets.}
The lists $[1,1,3]$ and $[3,1]$ both have support $\{1,3\}$.
Selecting from either may return name $1$ or name $3$, and cannot
return name $2$.  Appending another occurrence of name $1$ changes
either list but leaves its support unchanged.  The abstraction keeps
which names can be selected from each pool; it forgets their order
and how often each occurs.

During this phase, the machine neither uses the code register nor
retains a selected name outside
the pools.  Its pool instructions therefore act on support vectors
$\mathbf U=(U_i)_{i\in I}$ by
\[
\begin{aligned}
 \operatorname{clear}(j)&:\quad U_j:=\varnothing,\\
 \operatorname{copy}(i,j)&:\quad U_j:=U_i,\\
 \text{select and append}(i,j)&:\quad
       \text{choose }d\in U_i,\qquad U_j:=U_j\cup\{d\}.
\end{aligned}
\]
All components not indicated are unchanged.  Native operations and
finite-control steps retain exactly their original meaning, leaving
the support vector unchanged.  All instructions retain their original
source and target control states and exposed-symbol guards.
Write $\leadsto$ for these support
transitions on triples $(q,S,\mathbf U)$.

Support projection is exact in both directions.  Every concrete pool
step induces the displayed support step.  Conversely, from \emph{any}
concrete representative of $\mathbf U$, a selected $d\in U_i$ has an
actual occurrence in pool $i$, and selecting it realizes that support
step.  Clear and copy are immediate, and native operations depend
only on $q,S$.  By induction, every finite support path lifts from
every concrete representative of its starting support.  Pool order
and multiplicity cannot obstruct this lifting, because no instruction
inspects them.  In particular, regeneration length is controlled by
the native marker block, not by the length of a pool.

For a permutation $\pi$ of $[N]$, write
$\pi\mathbf U:=(\{\pi(d):d\in U_i\})_{i\in I}$.
Every silent support step is equivariant:
\begin{equation}\label{eq:support-equivariance}
 (q,S,\mathbf U)\leadsto(q',S',\mathbf U')
 \quad\Longrightarrow\quad
 (q,S,\pi\mathbf U)\leadsto(q',S',\pi\mathbf U').
\end{equation}
For selection, choose $\pi(d)$ in place of $d$; all other instructions
commute directly with $\pi$.  The native stack and finite control never
store or inspect a name.  The initial supports
\begin{equation}\label{eq:initial-support}
 U_R=[N],\qquad U_i=\varnothing\quad(i\ne R)
\end{equation}
are invariant under every such permutation.
Define the available set at audit entry by
\[
 \operatorname{avail}(\mathbf U):=U_H\cup U_T\cup U_R.
\]

\begin{lemma}[Requested names and available cardinality]
\label{lem:audit-symmetry}
From the fixed initialization above, a silent execution can reach an
audit entry with $E\subseteq\operatorname{avail}(\mathbf U)$ if and
only if one can reach an audit entry with
$|\operatorname{avail}(\mathbf U)|\geq|E|$.
\end{lemma}
\begin{proof}
The forward implication is immediate.  Conversely, project an execution
reaching at least $|E|$ available names to its support path.
Choose $|E|$ of these names and a permutation $\pi$ of $[N]$ sending
this chosen set onto $E$.  Applying $\pi$ to the entire support path
preserves all transitions by \eqref{eq:support-equivariance}, preserves
the initial supports by \eqref{eq:initial-support}, and makes all names
of $E$ available at the endpoint.  Lift this renamed support path from
the actual initial pool lists.  The resulting concrete execution has
the same native-stack and control path and the required endpoint.
\end{proof}

This proof does not rename the already emitted name segment
$B_N$, or assume that the ordered list $[1,\ldots,N]$ is itself fixed
by $\pi$.  It renames the \emph{support path} and then lifts from that
original list.  The lemma is about existential reachability from the
symmetric initial supports.  At an individual state, the number of
available names need not determine whether a particular $E$ is
available, as the following example illustrates.

\paragraph*{Example: renaming the whole silent path.}
Return to $E=\{1,3\}$ in Example~\ref{ex:partial-audit}.
Suppose some silent path reaches an audit entry whose available set
is $\{1,2\}$.  That endpoint cannot emit the requested audit.
Let $\pi$ exchange names $2$ and $3$ and fix name $1$.
Apply $\pi$ to every support along the path and to every selected
name.  The initial reserve support $\{1,2,3\}$ is unchanged, every
step remains valid, and the final available set becomes $\{1,3\}$.
The renamed path lifts from the actual initial list $[1,2,3]$ and
can therefore emit $\beta(1)\beta(1)\beta(3)$ at its endpoint.
This constructs another execution from the same initialization;
it does not claim that the original endpoint could emit that suffix.

\subsection{The 64-coordinate histogram}

For a support vector $\mathbf U$ and $d\in[N]$, let
\[
 J_{\mathbf U}(d):=\{i\in I:d\in U_i\}.
\]
The set $J_{\mathbf U}(d)$ is the \emph{membership pattern} of name
$d$: it records which of the six pools contain $d$.
The \emph{support histogram} is the vector
$\mathbf h=\hist(\mathbf U):=(h_J)_{J\subseteq I}$, where
\[
 h_J:=|\{d\in[N]:J_{\mathbf U}(d)=J\}|.
\]
Thus $h_J$ counts the names with pattern $J$.
There are $2^6=64$ coordinates, each in $\{0,\ldots,N\}$, and their
sum is $N$.  In particular, $h_{\varnothing}$ counts initialized names
absent from every pool; these names remain part of the universe.

\paragraph*{Example: equal pool sizes can hide a lost name.}
Take the partition and lossy generations of
Example~\ref{ex:move-comparison}, with $N=3$ and empty scratch pools.
Their histograms are
\begin{center}
\begin{tabular}{@{}ll@{}}
\toprule
Generation $(p_H,p_T,p_R)$ & Nonzero histogram coordinates\\
\midrule
$([2],[1],[3])$ & $h_{\{H\}}=h_{\{T\}}=h_{\{R\}}=1$\\
$([1],[1],[3])$ & $h_{\{H,T\}}=h_{\{R\}}=h_{\varnothing}=1$\\
\bottomrule
\end{tabular}
\end{center}
Each pool has one occurrence in both rows.  In the first row each
name belongs to exactly one pool.  In the second, name $1$ belongs
to both $H$ and $T$, name $3$ belongs to $R$, and name $2$ is absent.
The histogram records this overlap and loss, even though the three
pool sizes alone do not distinguish the rows.

In general, two support vectors have the same histogram exactly when
a permutation of $[N]$ sends one to the other.  A permutation plainly
preserves the histogram.  Conversely, suppose the histograms agree.
For each pattern $J\subseteq I$, the two support vectors have the
same number of names with pattern $J$.  Match these names bijectively.
Combining the matches for all patterns gives the required permutation
of $[N]$.

We define abstract transitions on $(q,S,\mathbf h)$ before stating
their exactness.  All instructions retain their original source and
target control states and exposed-symbol guards.
Clear and copy send a pattern $J$ to a pattern $\phi(J)$:
clear of $j$ removes $j$, while copy from $i$ to $j$ sets membership of
$j$ equal to that of $i$ and leaves membership in every other pool
unchanged.  Set
\[
 h'_{J'}:=\sum_{J:\phi(J)=J'}h_J.
\]
For example, clearing $R'$ sends both $\{R,R'\}$ and $\{R\}$ to
$\{R\}$, so their counts are added.  Copying $R'$ to $R$ sends
$\{R'\}$ to $\{R,R'\}$ but sends $\{R\}$ to $\varnothing$:
copy overwrites the destination pool.
For selection from $i$ and append to $j$, choose a pattern $J$ with
$i\in J$ and $h_J>0$.  If $j\notin J$, decrease $h_J$ by one and
increase $h_{J\cup\{j\}}$ by one; if $j\in J$, leave the histogram
unchanged.  A native instruction has exactly its original guard and
partial storage operation, and carries the histogram unchanged.
These are all instructions of the silent phase.  Write $\Rightarrow$
for this abstract transition relation.

\paragraph*{Example: selecting the same name again.}
Start with $N=3$, $U_R=\{1,2,3\}$, and all other supports empty.
Consider the first two selections from $R$ into $R'$ during a
regeneration.  The only potentially nonzero histogram coordinates
in these steps are shown below:
\begin{center}
\begin{tabular}{@{}lll@{}}
\toprule
Selections so far & $h_{\{R\}}$ & $h_{\{R,R'\}}$\\
\midrule
None & $3$ & $0$\\
Select $1$ once & $2$ & $1$\\
Select $1$ and then $1$ again & $2$ & $1$\\
Select $1$ and then $2$ & $1$ & $2$\\
\bottomrule
\end{tabular}
\end{center}
The last two rows are alternative second steps.  Selecting the same
name again adds an occurrence to $R'$ without changing any support.
Selecting name $2$ changes its pattern from $\{R\}$ to $\{R,R'\}$.
The source pool $R$ is unchanged throughout.  These descriptions
specify choices made by an execution; the machine does not test
whether two selected names are equal.

For a concrete silent configuration $c=(q,S,\mathbf r)$, with all
pools finite lists over $[N]$, define
\[
 \Pi(c):=(q,S,\hist(\mathbf U(\mathbf r))).
\]
The unused code register is omitted from both configurations.
Let $\to$ denote one concrete silent step.

\begin{lemma}[Exact histogram transitions]\label{lem:quotient}
For such $c$ and any abstract configuration~$\eta$,
\[
 \Pi(c)\Rightarrow\eta
 \quad\Longleftrightarrow\quad
 \exists c'\,[\,c\to c'\ \land\ \Pi(c')=\eta\,].
\]
\end{lemma}
\begin{proof}
Clear and copy have exactly the pattern update $\phi$, so summing over
its inverse images gives their concrete histogram.  Every concrete
selection chooses one name from some pattern $J$ with $i\in J$ and
$h_J>0$, and adding an occurrence has the displayed effect on that
name's pattern.  Conversely, in \emph{every} representative of a
histogram with $h_J>0$, there is such a name.  It has an occurrence in
pool $i$, and selecting it realizes the abstract step.  Multiplicities
do not matter.  Native guards and operation definedness are unchanged,
since $q,S$ are retained exactly.
\end{proof}

Thus every finite abstract path lifts from the specified concrete
initial configuration.  Different steps may select different names
from the same pattern: at each step an appropriate name exists in the
current representative, and no remembered name creates a hidden
constraint on later choices.  Unlike the compiler's finite-output
correspondence, this is an exact one-step quotient of the silent
transition system.

At audit entry the scratch pools are empty.  Consequently
\[
 |\operatorname{avail}(\mathbf U)|=N-h_{\varnothing}.
\]
By Lemma~\ref{lem:audit-symmetry}, existential reachability of an entry
allowing the requested audit is therefore equivalent to reachability
of an audit-entry state satisfying
\begin{equation}\label{eq:audit-histogram-goal}
 N-h_{\varnothing}\geq|E|.
\end{equation}
This is a reachability criterion from the symmetric initialization.
It does not say that every audit entry satisfying the inequality
contains all the particular names in $E$.
For an empty audit the condition has right-hand side zero, but audit
entry must still be reached.  For a full audit it requires
$h_{\varnothing}=0$.

\subsection{Polynomial control expansion}

Let $r=|\States|$ be the number of control states of the fixed audited
machine, including all private phases.  Construct an ordinary
nondeterministic native order-$k$ system whose control consists of a
machine state and a histogram.  A support vector has six membership
bits for each of the $N$ named elements, allowing $2^{6N}$ different
vectors.  A histogram instead has a fixed number of coordinates:
each of its $64$ entries is an integer between zero and $N$.
Consequently there are at most
\[
 r(N+1)^{64}
\]
such states.  The initial histogram has $h_{\{R\}}=N$ and all other
coordinates zero.  Include the abstract transitions defined above and
retain the original native operations.  Because the dimension is
fixed, we can enumerate all nonnegative integer histograms whose
coordinates sum to $N$, together with their permitted updates, in
polynomial time.  The native alphabet remains fixed.
The explicit initial stack $\iota_{Q_{N,x}}(S_A^0)$ has size
$O(N+|x|+1)$.  If the reachability algorithm starts from a fixed bottom
configuration, polynomially many initial control states install this
stack.  The targets are precisely the audit-entry controls satisfying
\eqref{eq:audit-histogram-goal}.

Since $N,|x|\leq|w|$, the reachability instance has size polynomial in
$|w|$.  Lemma~\ref{lem:quotient} excludes spurious abstract paths, and
Lemma~\ref{lem:audit-symmetry} identifies the correct target condition.
For fixed $k$, substituting a polynomial instance size into the bound
of Proposition~\ref{prop:reachability} still gives $\EXP{k-1}$ time.

\begin{proposition}[Upper bound for the entire output language]\label{prop:upper}
For every fixed native order-$k$ source automaton $A$ as in
Section~\ref{sec:source}, with $k\geq2$, the language $\Out(M_A)$ belongs to
$\EXP{k-1}$.  So does the language
\[
 \{\pre(\comb(w)):w\in\Out(M_A)\}
\]
of preorder encodings of its compiled finite trees.
\end{proposition}
\begin{proof}
For words, use the parsing, histogram reachability, and audit-target
construction above.  No conservation or correctness of the simulated
input head is assumed.
For a tree preorder candidate, first parse the ranked tree and check
that it belongs to the image of \eqref{eq:comb}.  If so, recover its
unique word $w$ and apply the word procedure; otherwise reject.
The decoding is linear time and never increases the word length.
Proposition~\ref{prop:tree-compilation} makes this reduction exact for every
candidate, including those whose decoded audits are partial.
\end{proof}

\subsection{Proof of the main theorem}

\begin{proof}[Proof of Theorem~\ref{thm:main}]
Fix $m\geq1$ and put $k=m+1$.  Choose the fixed complete native source
$A_k$ of Lemma~\ref{lem:fixed-source}, and set
\[
 L_m:=\Out(M_{A_k}).
\]
Proposition~\ref{prop:reduction} makes this language $\EXP{k-1}$-hard under
logspace many-one reductions.  Proposition~\ref{prop:compilation} supplies a
fixed word scheme of order at most $k+4=m+5$, and
Proposition~\ref{prop:upper} gives membership in $\EXP{k-1}=\EXP{m}$.

For trees, set
\[
 K_m:=\{\pre(\comb(w)):w\in\Out(M_{A_k})\}.
\]
Proposition~\ref{prop:tree-compilation} supplies a fixed tree scheme of order
at most $k+3=m+4$.  Apply $\pre\circ\comb$ to the reduction word
$f(x)$ of Proposition~\ref{prop:reduction}, which uses $N=|x|+1$ names.
Concretely, insert $\br$ before every code block and append $\END$.
The resulting map is logspace computable and has size
$O((|x|+1)^2)$.  Injectivity of $\comb$ and the compilation equality
preserve membership, proving $\EXP{m}$-hardness.
Proposition~\ref{prop:upper} supplies the matching upper bound.
\end{proof}

\begingroup
\interlinepenalty=10000
\bibliographystyle{plainnat}
\bibliography{references}
\endgroup

\clearpage
\appendix
\section{Normalizing labelled iterated pushdowns}\label{app:normalization}

The external characterization in Proposition~\ref{prop:engelfriet} uses
labelled iterated pushdowns. This appendix supplies the conversion to
the ordinary native source automata used in the main construction.
The storage order and the number of input heads are preserved.

\subsection{Labelled stores and instructions}

Fix $k\geq2$ and a labelled $P^k$-automaton
$A^{\mathrm{lab}}$. Its input and acceptance conventions are those
of Section~\ref{sec:source}, and $L(A^{\mathrm{lab}})$ denotes its
accepted language. For each $1\leq j\leq k$, let $\Gamma_j$
be the finite alphabet of level-$j$ labels used by this automaton,
including its initial labels. Labelled stores are written top first.
A level-one store is a nonempty word $[a_1,\ldots,a_\ell]$ over
$\Gamma_1$. For $j\geq2$, a level-$j$ store is a nonempty list
\[
 S=[(\gamma_1,S_1),\ldots,(\gamma_\ell,S_\ell)],
 \qquad \gamma_t\in\Gamma_j,
\]
where each $S_t$ is a level-$(j-1)$ store. Its \emph{active path}
consists of the first cell, the first cell of its lower store, and so
on down to level one.

Instructions are defined inductively by level. Identity is available
at every level. The labelled instruction
$\operatorname{pop}^{\mathrm{lab}}_j$
removes the first cell and is undefined on a one-cell store.
At level one, $\operatorname{push}^{\mathrm{lab}}_1(a)$, for
$a\in\Gamma_1$, prepends the letter $a$.
For $j\geq2$, a label $\gamma\in\Gamma_j$, and an instruction
$f$ of level $j-1$, define
\[
 \begin{split}
 &\operatorname{push}^{\mathrm{lab}}_j(\gamma,f)
 \bigl([(\gamma_1,S_1),\ldots,(\gamma_\ell,S_\ell)]\bigr)\\
 &\qquad=[(\gamma,f(S_1)),(\gamma_1,S_1),\ldots,(\gamma_\ell,S_\ell)]
 \end{split}
\]
when $f(S_1)$ is defined; otherwise this instruction is undefined.
Thus a labelled push copies the current lower store and applies $f$
only to the new copy. The old cell and its lower store are retained.
A labelled test checks the top label, or applies a lower-level test
to the lower store of the top cell. Thus nested tests inspect labels
on the active path.
The initial store has one cell at every level, with fixed labels.
These are Engelfriet's iterated storage operations and initialization
convention, with list orientation reversed
\citep[Section~1.3]{Engelfriet1991}. Although the ambient storage
definition permits infinitely many labels, a fixed automaton uses
only finitely many labels and instructions, including the
instructions nested inside its pushes.

\paragraph*{Example: a labelled push and pop.}
Take $k=2$, level-one letters $a,b$, and level-two labels
$\alpha_0,\alpha_1$. Start with
\[
 S_0:=[(\alpha_0,[a,b])].
\]
The outer store has one cell, labelled $\alpha_0$; its lower store has
two letters, with $a$ on top. Apply
$\operatorname{push}^{\mathrm{lab}}_2
(\alpha_1,\operatorname{pop}^{\mathrm{lab}}_1)$.
This makes a copy of $[a,b]$, removes $a$ from that copy, and uses
the result as the lower store of a new cell labelled $\alpha_1$.
The resulting store is
\[
 S_1:=[(\alpha_1,[b]),(\alpha_0,[a,b])].
\]
The original cell is unchanged. A subsequent
$\operatorname{pop}^{\mathrm{lab}}_2$ removes the new cell and
returns to $S_0$.
By contrast, applying
$\operatorname{push}^{\mathrm{lab}}_2
(\alpha_0,\operatorname{pop}^{\mathrm{lab}}_1)$ directly to $S_1$
is undefined: the nested pop would have to remove the sole letter
of $[b]$. The definedness of a labelled push therefore depends on
its lower instruction, even though the outer store can always grow.

\subsection{Native representations and lazy headers}

We encode labels and information about singleton stores in a finite
native alphabet. Each level-one labelled letter $a$ is represented
by a tagged native symbol $(a,0)$ or $(a,1)$.
There is also a finite alphabet of \emph{header symbols}
\[
 \{\mathsf{Header}(\eta_2,\ldots,\eta_k):
       \eta_j\in\Gamma_j\times\{0,1\}\}.
\]
The tagged letters, headers, and permanent native bottom $\bot$
are disjoint. Each tagged pair and each entire header is one native
symbol. Header fields are numbered by the levels $2,\ldots,k$
they represent.

The level-one labelled store $[a_1,\ldots,a_\ell]$ is represented
by a native word of the form
\begin{equation}
 \bot\,(a_\ell,1)(a_{\ell-1},0)\cdots(a_1,0)\,
 \mathsf{Header}((\gamma_2,b_2),\ldots,(\gamma_k,b_k)).
 \label{eq:normalization-word}
\end{equation}
For $\ell=1$, the tagged-letter portion is just $(a_1,1)$.
In the header, $\gamma_j\in\Gamma_j$ and $b_j\in\{0,1\}$.
The tagged bit marks the last level-one cell. Header field $j$
stores a level-$j$ label and a bit indicating whether its cell is
the last cell of its containing labelled store.
These bits provide the bottom checks required by labelled pops.

\paragraph*{Example: reading the two bottom bits.}
Continue with the order-two stores $S_0$ and $S_1$ above. Put
\[
 \begin{aligned}
 w_0&:=\bot\,(b,1)(a,0)\,
             \mathsf{Header}((\alpha_0,1)),\\
 w_1&:=\bot\,(b,1)\,
             \mathsf{Header}((\alpha_1,0)).
 \end{aligned}
\]
The native representations of $S_0$ and $S_1$ are $[w_0]$ and
$[w_1,w_0]$, respectively. Native words have their top on the right,
so the header is exposed first. Beneath it, $w_0$ contains $a$ above $b$,
just as the labelled word $[a,b]$ does. The tag $(b,1)$ marks the
last level-one letter, while $(a,0)$ marks a letter that can be
popped. The header field $(\alpha_0,1)$ marks the last outer cell;
this cell is last both in $S_0$ and in $S_1$.
In $w_1$, the letter bit is one but the header bit is zero:
the lower store $[b]$ is a singleton, whereas its outer cell has
another cell below it. Thus the bits record the two levels
separately.

Higher-level copying can leave old ancestor fields in dormant words.
Here a word is \emph{dormant} when it is not the exposed word on
the active path.
The representation therefore is a relation, rather than a unique
encoding. For a native stack $T$ whose exposed word ends in a
header, let $\operatorname{hdr}(T)$ be that header. This notation
is used only when such a header is present. Write
$\mathbf1_{t=\ell}$ for one if $t=\ell$ and zero otherwise.
Define the relation $E_j(S,T)$ between labelled level-$j$
stores and native order-$j$ stacks recursively:
\begin{itemize}
\item $E_1([a_1,\ldots,a_\ell],T)$ holds if $T$ is the word
  in \eqref{eq:normalization-word}, with arbitrary header fields.
\item For $j\geq2$,
  $E_j([(\gamma_1,S_1),\ldots,(\gamma_\ell,S_\ell)],
       [T_1,\ldots,T_\ell])$ holds if, for each $t$,
  $E_{j-1}(S_t,T_t)$ holds and field $j$ of
  $\operatorname{hdr}(T_t)$ is
  $(\gamma_t,\mathbf1_{t=\ell})$.
\end{itemize}
In particular, $E_j$ requires lists of the same length and
constrains no header field above level $j$.
Changing only fields $j+1,\ldots,k$ of the exposed header therefore
preserves $E_j$.
If $E_k(S,T)$ holds, the exposed header of $T$ contains the
correct labels and bottom bits at levels $2,\ldots,k$ on the
active path of $S$; the adjacent tagged letter provides the
corresponding level-one information.
For a dormant component, only the fields describing that component
and its own lower stores must be current. Fields describing its
ancestors will be repaired when that component becomes active.

\begin{samepage}
\paragraph*{Example: a dormant word may have an old ancestor field.}
Now take $k=3$ and distinct level-three labels $\rho,\sigma$.
Let $u_1$ be the word $w_1$ above with field three
$(\rho,1)$ appended to its header, and let $u_0$ be $w_0$ with
field three $(\sigma,0)$ appended. Then
\[
 E_3\bigl([(\rho,S_1)],\,[[u_1,u_0]]\bigr)
\]
holds. To check this, first apply $E_2$ to $S_1$ and $[u_1,u_0]$:
their level-one words and level-two header fields agree exactly as in
the previous example. Next, the sole level-three cell requires
field three of the exposed word $u_1$ to be $(\rho,1)$.
There is no such requirement on the dormant word $u_0$.
Its field $(\sigma,0)$ may describe an older ancestor.
If $u_0$ becomes exposed while the current outer cell is retained,
that field must be repaired to $(\rho,1)$.
The macros below implement this repair when a pop exposes an older
component.
\end{samepage}

\subsection{Deterministic instruction macros}

We use macros in the sense of Section~\ref{sec:native}, with only
native instructions and nonaccepting internal states. Entry and return
are designated control states, independently of the stack contents.
A deterministic macro defines a partial map on native stacks: its value
is the stack at return, and it is undefined if no return is reached.
Tests use two return states to report their Boolean value.

\begin{lemma}[Same-order normalization]
\label{lem:labelled-normalization}
Let $k\geq2$, and let $A^{\mathrm{lab}}$ be a fixed nondeterministic
two-way automaton with labelled storage $P^k$ and one input head.
There is an equivalent fixed native source automaton $A$ of order $k$,
also with one input head. Each storage instruction of $A^{\mathrm{lab}}$
is implemented by a deterministic partial macro whose length is bounded
independently of the store size.
\end{lemma}

\begin{proof}
For an instruction $f$ on full labelled level-$k$ stores, we
construct a native partial macro $\widehat f$.
Write $f(S)\downarrow$ when $f$ is defined at $S$, and
likewise for $\widehat f$. We require
\begin{equation}
 \begin{split}
 E_k(S,T)&\ \Longrightarrow\
 \bigl(f(S)\downarrow\ \Longleftrightarrow\
       \widehat f(T)\downarrow\bigr),\\
 E_k(S,T)\text{ and }f(S)\downarrow
 &\ \Longrightarrow\ E_k(f(S),\widehat f(T)).
 \end{split}
 \label{eq:normalization-correctness}
\end{equation}
The precondition $E_k(S,T)$ is a property of the represented
stacks; it is not part of the definition of a macro entry or return.

\paragraph{Headers and tests.}
A complete header can be held in finite control, since $k$ and
the label alphabets are fixed. The header is read by testing the
exposed native symbol. A finite table of native rewrites implements
each change to its fields. Each rewrite can alternatively be implemented
by a native pop followed by a push. To inspect a level-one letter,
save the header in finite control and pop it. Inspect the exposed
tagged letter, then push the saved header back. Higher-level label
tests read their corresponding header fields. Nested labelled tests therefore
have exact deterministic implementations that restore the stack and take a
bounded number of native steps.

\paragraph{Induction on the instruction level.}
We prove a slightly stronger property to handle nested instructions.
Suppose that the active labelled level-$i$ store $S$ and its native
component $T$ satisfy $E_i(S,T)$ at entry.
For an instruction $f$ of level $i$, its implementation returns
exactly when $f(S)$ is defined. At return, the resulting component
$T'$ satisfies $E_i(f(S),T')$, and fields $i+1,\ldots,k$ of its
exposed header have the same values as at entry.
Those fields describe unchanged ancestor cells. Their values are
available in the exposed header at entry. The cases below prove this
property by induction on $i$.

For a level-one labelled push, remove the header, push the new tagged
letter with bit zero, and reinstall the header. For a level-one
labelled pop, remove the header and check that the exposed tagged
letter has bit zero; pop that letter and reinstall the header.
A bit one blocks the macro. Thus a successful pop leaves at least
one tagged letter above $\bot$. Identity leaves the stack
unchanged. These cases preserve every header field.

For $i\geq2$, consider
$\operatorname{pop}^{\mathrm{lab}}_i$.
Check that the exposed header has $b_i=0$, save its fields
$i+1,\ldots,k$ in finite control, and execute native $\pop{i}$.
In the newly exposed header, replace precisely the saved higher
fields and retain fields $2,\ldots,i$.
Under $E_i$, the check $b_i=0$ is equivalent to the labelled
level-$i$ list having at least two cells. The native pop is
therefore defined exactly when the labelled pop is. The newly
exposed component already has the correct label and bottom bit for its
own cell, and its lower store is correctly represented. Only the fields
for unchanged ancestor cells need repair.

For $\operatorname{push}^{\mathrm{lab}}_i(\gamma,f)$, execute
native $\push{i}$ to duplicate the active order-$(i-1)$
component. On the active copy, change header field $i$ to
$(\gamma,0)$, retaining all other fields, and execute the macro
for $f$ on that copy. Copying preserves every recursive
$E_{i-1}$ condition. The new field describes a new top cell,
which is not the last cell. The old top cell keeps its old label
and bottom bit, which remain correct after it moves one position
down the list. By induction, a successful implementation of $f$
has its exact lower-store effect and preserves the ancestor fields,
including the newly installed field $(\gamma,0)$.
If $f$ is undefined, its macro has no return; the partly modified
copy then remains in nonaccepting internal control.

In each case, the recursive representation conditions below the level
being modified are preserved. Only the exposed header fields for higher
levels may need repair. This proves \eqref{eq:normalization-correctness}
in both directions. If a bottom check fails or a nested instruction is
undefined, the macro cannot reach a return state.
All branch conditions inspect a symbol from a fixed finite alphabet,
so the macros are deterministic once the labelled instruction is
chosen.

\paragraph{Bounded length.}
Header access and each level-one instruction require a constant
number of native steps. A higher-level pop also requires only a
constant number of steps: the entire header is one symbol.
A higher-level push adds a constant number of steps to the length
of the macro for its fixed lower-level instruction.
The recursive calls have depth at most $k$ and can be expanded
into finitely many control states. Induction therefore gives a
constant bound for each fixed instruction, on both successful and
blocked executions. The bound does not depend on the sizes of any
of the represented stores. There is no runtime call stack in this
macro expansion.

\paragraph{Initialization and automaton simulation.}
The initial labelled store has one cell at every level. Its labels
are fixed by $A^{\mathrm{lab}}$. Choose the native representation
with the same singleton structure, one tagged letter with bit one,
and a header whose bottom bits are all one. Its sole native word
is $\bot u_A$ for a fixed finite word $u_A$, as required in
Section~\ref{sec:source}.

To simulate a transition of $A^{\mathrm{lab}}$, first check its
input and storage tests and its endmarker conditions, then run its
instruction macro, and only on return perform its input-head move
and control-state update.
The input head remains stationary during the macro. Native steps
that do not inspect the input are implemented with the same
instruction for each of the finitely many possible scanned symbols.
Only states corresponding to accepting states of
$A^{\mathrm{lab}}$ are accepting in $A$.
Starting from the represented initial store,
\eqref{eq:normalization-correctness} and exact test evaluation show
by induction that every completed transition implementation has its
prescribed labelled effect, and every enabled labelled transition
has such an implementation. Intermediate control cannot accept or
start another labelled transition. Finite accepting paths therefore correspond
in both directions, so $L(A)=L(A^{\mathrm{lab}})$.
All alphabets and control tables are fixed, and the construction
adds neither an input head nor a stack level.
\end{proof}

\begin{samepage}
\paragraph*{Example: why ancestor repair is needed.}
Return to the order-three representation
$E_3([(\rho,S_1)],[[u_1,u_0]])$ above, and apply
$\operatorname{push}^{\mathrm{lab}}_3
(\rho,\operatorname{pop}^{\mathrm{lab}}_2)$.
The new outer cell reuses label $\rho$ and is placed above the
original cell. It is therefore not the last cell. Its lower store is
obtained by popping $S_1$, which gives $S_0$. The labelled result is
therefore
\[
 [(\rho,S_0),(\rho,S_1)].
\]
The native macro carries this out in three stages.
First, $\push{3}$ gives
$[[u_1,u_0],[u_1,u_0]]$.
Second, it changes field three of the exposed copy of $u_1$ to
$(\rho,0)$; the other words are unchanged.
Third, the nested level-two pop saves this new field, performs
$\pop{2}$, and exposes the copied word $u_0$.
That word still has field three $(\sigma,0)$, so the macro replaces
it by the saved field $(\rho,0)$.
Call the repaired word $u'_0$. Its own level-two field remains
$(\alpha_0,1)$, as required for the one-cell level-two store $S_0$.
The final native stack is
$[[u'_0],[u_1,u_0]]$, which represents the displayed labelled result.
The relation $E_j$ permits the stale fields while their words are
dormant, and the pop macro repairs exactly the fields that become
relevant. No traversal of dormant words is required.
\end{samepage}

\end{document}